\documentclass{article} % For LaTeX2e
\usepackage{iclr2027_conference,times}
\iclrfinalcopy

\usepackage{amsmath,amssymb,amsfonts,mathtools,amsthm}
\usepackage{graphicx}
\usepackage{textcomp}
\usepackage{xcolor}
\usepackage{booktabs}
\newsavebox{\tabfitbox}
\newcommand{\fitcolumn}[1]{\sbox{\tabfitbox}{#1}\ifdim\wd\tabfitbox>\columnwidth\resizebox{\columnwidth}{!}{\usebox{\tabfitbox}}\else\usebox{\tabfitbox}\fi}
\newcommand{\fittext}[1]{\sbox{\tabfitbox}{#1}\ifdim\wd\tabfitbox>\textwidth\resizebox{\textwidth}{!}{\usebox{\tabfitbox}}\else\usebox{\tabfitbox}\fi}
\usepackage{algorithm}
\usepackage{algpseudocode}
\usepackage{tikz}
\usetikzlibrary{arrows.meta,positioning,fit,calc,shapes.geometric,backgrounds}
\usepackage[caption=false,font=footnotesize]{subfig}
\let\cite\citep
\newcommand{\dphi}{\Delta\Phi}
\usepackage{hyperref}
\usepackage{url}
\graphicspath{{overleaf-ieee/}{paper/overleaf-ieee/}{./}}

\def\BibTeX{{\rm B\kern-.05em{\sc i\kern-.025em b}\kern-.08em
    T\kern-.1667em\lower.7ex\hbox{E}\kern-.125emX}}

\title{Learning to Bargain through an Allocation-Sensitive Value Bridge}

\author{Mazen Omar Hamid \\
Diercks School of Advanced Computing \\
Milwaukee School of Engineering \\
Milwaukee, WI USA \\
\texttt{hamidm@msoe.edu} \\
\And
Jeremy Kedziora \\
Diercks School of Advanced Computing \\
Milwaukee School of Engineering \\
Milwaukee, WI USA \\
\texttt{kedziora@msoe.edu}
}

\begin{document}

\maketitle

\begin{abstract}
    Learning to bargain within a larger sequential decision problem requires agents to identify which exchanges to make and which proposals others will accept. When the value of an exchange is endogenous to the surrounding task, agents face sparse and high variance reward signals during bargaining. We introduce a hierarchical reinforcement-learning framework that addresses this by learning an allocation-sensitive value bridge that provides immediate post-bargaining feedback without prescribing agent behavior or relying on negotiation demonstrations. We test this framework in a four-player variant of the board game Settlers of Catan with two independently seeded self-play league runs. Our experiments demonstrate that agents trained with the value bridge win more often against common opponents, reach agreement more often, and rely more on negotiated player exchange. This performance improvement is attributable to gains in bargainer ability. Ablations show that without the value bridge the bargainer loses selectivity, performs no better than a random bargainer, and the complete agent wins well below par. These results show that economically recognizable bargaining behavior can emerge from task-oriented self-play using a learned interface between negotiation and long-horizon control.
\end{abstract}

%\noindent\textbf{Keywords:} reinforcement learning, multi-agent systems, hierarchical reinforcement learning, bargaining, negotiation, self-play, Settlers of Catan

%%%%%%%%%%%%%%%%%%%%%%%%%%%%%%%%%%%%%%%%%%%%%%%%%%%%%%%%%%
\section{Introduction}
\noindent Bargaining is often embedded within a larger sequential decision problem. In such settings, an agent must determine not only which proposals others will accept, but also which exchanges will improve its downstream prospects. This creates a difficult credit-assignment problem: the value of an exchange depends on the surrounding state and policy, and its consequences may become apparent only after many subsequent decisions. Bargaining from delayed task reward alone can provide a sparse, high-variance signal, because bargaining decisions are many and short-lived, and each one’s effect on the value may be small relative to the error of a value estimator.  Assigning fixed values to exchanged assets ignores their state-dependent strategic value. The central challenge is therefore to provide bargaining-specific feedback without prescribing which exchanges should be made.

We introduce an allocation-sensitive \emph{value bridge} for learning bargaining via hierarchical reinforcement learning. We represent the environment as two linked stochastic games: a macro game governing the surrounding control problem and a state-conditioned bargaining game governing proposed reallocations. A macro policy decides when to initiate bargaining, and a specialized bargaining policy constructs proposals and responds to other agents. To connect these policies, we train an auxiliary critic to predict macro-game returns from a restricted representation of the current resource allocation and strategic context; this value-bridge does not impose fixed asset prices or prescribe bargaining behavior. When bargaining changes the allocation, the corresponding change in the auxiliary critic's estimate supplies immediate feedback to the bargaining policy.

%The value bridge does not impose fixed asset prices, imitate negotiation demonstrations, or prescribe bargaining behavior. Because it is trained from macro-game returns, it can assign different values to the same exchange in different strategic contexts. Its restricted input makes the state dimensions controlled by bargaining salient, providing a controller-aligned shaping signal for an otherwise long-horizon objective. The resulting signal resembles a learned potential difference but does not satisfy the assumptions required for classical policy-invariance guarantees; we therefore evaluate its usefulness empirically.

We study the framework in a four-player implementation of the popular board game \emph{Settlers of Catan}, where resource exchanges influence a long sequence of stochastic, strategic decisions. Across two independent self-play league runs, the complete hierarchy improves its win rate against common opponents during training. Policy-swap experiments localize much of this improvement to the learned bargaining policy. Training also produces more selective proposals, fewer but more successful counteroffers, and greater effective use of bargaining. Targeted ablations further indicate that removed or poorly aligned bridge signals fail to reproduce the performance of the complete system. Together, these results provide evidence that economically recognizable bargaining behavior can emerge from task-oriented self-play when a learned value interface connects negotiation to long-horizon control.

Our contributions are threefold:

\begin{enumerate}
\item We formulate task-embedded bargaining as a state-conditioned stochastic game linked to a surrounding control problem through bargaining initiation, implemented reallocations, and macro continuation value.

\item We introduce an allocation-sensitive value bridge that converts changes in a learned, policy-aligned continuation-value surrogate into immediate feedback for a specialized bargaining policy.

\item We evaluate the hierarchy using common-opponent comparisons, policy swaps, behavioral measurements, and targeted ablations, finding improved task performance and increasingly selective bargaining across two self-play league runs.

\end{enumerate}

%Existing work has learned negotiation policies from dialogue data, fixed bargaining objectives, or direct task rewards. Prior Catan agents have also learned strategic trading behavior or incorporated negotiation into broader game play \citep{cuayahuitl2015strategic,gendre2020playing}. 

%%%%%%%%%%%%%%%%%%%%%%%%%%%%%%%%%%%%%%%%%%%%%%%%%%%%%%%%%%%%%%%%%%%%%%
\section{Related Work}
\label{sec:related}
%\noindent This work sits at the intersection of three lines of research: multi-agent bargaining and the economic theory of sequential offers, Hierarchical reinforcement learning and credit assignment, and deep reinforcement learning for complex board games

\paragraph{Learning to bargain.}
Learned bargaining has been studied in structured allocation problems, dialogue systems, and multi-agent environments. Prior approaches learn from negotiation corpora, self-play, rollout-based planning, or explicit negotiation outcomes \citep{lewis2017deal,he2018decoupling,cao2018emergent,foerster2018learning}. More recent work uses pretrained or fine-tuned language models to negotiate through natural-language interaction \citep{fu2023improving,abdelnabi2024llm,cao2025survey}. These settings primarily study communication, reasoning, or agreement under a specified bargaining objective. In task-embedded negotiation, Diplomacy agents evaluate agreements with learned value functions \citep{kramar2022negotiation,fair2022human}; there the value function prices agreements under a fixed protocol with known unit values, whereas here the per-trade value is learned from outcome alone and conditions on the whole allocation. We instead study a structured bargaining protocol inspired by \cite{rubinstein1982perfect}, \cite{binmore1986nash}, \cite{osborne1990bargaining}, and \cite{krishnaserrano} embedded in a stochastic game, where preferences over exchanges are induced by the surrounding task and change with the strategic state. Our agents receive neither negotiation demonstrations nor fixed utilities for the exchanged resources.

%Classical noncooperative bargaining theory characterizes equilibrium behavior under specified preferences, information, and bargaining protocols \citep{rubinstein1982perfect,binmore1986nash,osborne1990bargaining,krishnaserrano}. We take the protocol as part of the environment but do not assume that agents know their utilities over feasible exchanges. Those preferences must instead be learned from the exchanges' effects on continuation play.

\paragraph{Hierarchical reinforcement learning and credit assignment.}
Hierarchical reinforcement learning decomposes long-horizon problems into temporally or functionally distinct controllers \citep{sutton1999between,kulkarni2016hierarchical,vezhnevets2017feudal}. Our hierarchy is specified by the environment's institutional structure: a macro policy controls the surrounding game, while a bargaining policy acts within bargaining instances. The principal challenge is not discovering this decomposition, but communicating long-horizon task value to the bargaining policy.

Our value bridge is related to auxiliary value prediction, reward shaping, and methods for assigning delayed returns to earlier decisions \citep{jaderberg2017reinforcement,ng1999policy,arjona2019rudder}. Classical potential-based shaping preserves optimal policies when rewards are transformed using an appropriately discounted difference of a fixed potential \citep{ng1999policy}. Our bridge instead uses the change in a concurrently learned, allocation-sensitive continuation-value estimate to train a separate policy. Because the bargaining policy discounts bargaining rewards differently and the learned potential changes during training, the standard policy-invariance guarantee does not apply. We treat the bridge as an approximate, policy-aligned credit-assignment mechanism and evaluate its effects through task performance, policy swaps, and targeted ablations.

\paragraph{Catan and task-embedded bargaining.}
Early work on Catan studied planning, reinforcement learning, and handcrafted or learned policies for its large, stochastic action space \citep{thomas2003real,szita2010reinforcement,xenou2019deep,gendre2020playing}. These systems either disable in-game trading, fix it to a hand-written heuristic, or fold it into a single flat action space alongside every other game action. Closest to our setting, \citet{cuayahuitl2015strategic} and \citet{keizer2017evaluating} trained strategic dialogue policies to propose, accept, reject, and counter resource exchanges in Catan. This work established that bargaining behavior can be learned from interaction. Our focus is complementary: we jointly train a specialized bargaining policy and a policy for the surrounding sequential task, and derive bargaining feedback from a learned estimate of the reallocations' downstream task value. The contribution is therefore not the introduction of learned trading in Catan, but a learned value interface between bargaining and long-horizon control.

% \paragraph{Self-play, leagues, and PPO.} Both policies use proximal policy optimization \cite{schulman2017proximal}. The league extension draws on the population-training approach of AlphaStar \cite{vinyals2019grandmaster}: historical policies and specialized opponents provide a changing training population. We use variance-weighted PFSP for recent and exploiter snapshots, together with uniformly sampled historical anchors. These are established population-training ideas, not the methodological novelty claimed here. Our focus is their use with a learned task--bargaining interface. The auxiliary resource critic uses generalized advantage estimation \cite{schulman2016high} on its own reward-channel returns, with parameters and an optimizer separate from the macro actor and primary game critic.

% \paragraph{Self-play and opponent populations.}
% Self-play has produced strong policies in complex competitive and mixed-motive games, while population-based and league methods reduce cycling and overfitting to a single contemporary opponent \citep{silver2018general,berner2019dota,jaderberg2019human,bakhtin2022human}. We use population-based self-play to expose both policies to varied partners and opponents. Our use of self-play is methodological rather than itself a contribution; the paper asks whether an allocation-sensitive value bridge enables useful bargaining behavior to emerge within this training regime.

%%%%%%%%%%%%%%%%%%%%%%%%%%%%%%%%%%%%%%%%%%%%%%%%%%%%%%%%%%%%%%%%%%%%%%
\section{Problem Setting and Hierarchical Formulation}\label{sec:background}
\label{sec:hierarchy}% Compilation-only alias for the inherited cross-reference.
\noindent We consider environments in which a structured bargaining process is embedded within a larger sequential decision problem.  In this situation, the full decision problem contains two qualitatively different classes of actions, those which alter the environment and those which specifically construct and evaluate proposed reallocations of assets. %Accordingly, we represent each agent using a pair of policies: one to manage the larger control problem and determine when bargaining should be initiated; and a second to manage bargaining directly by constructing proposals and responding to the proposals of other agents.

We model this structure using two linked stochastic games: a macro game $G_M$, which governs the outer control problem, and a state-conditioned bargaining game $G_B(\cdot)$, which governs negotiation over transferable assets. A macro action initiates the bargaining game, and the terminal outcome of bargaining determines the state from which the macro game resumes. %Consequently, the macro game determines both the strategic context in which bargaining occurs and the  value of its possible outcomes.

%%%%%%%%%%%%%%%%%%%%%%%%%%%%%%%%%%%%%%%%%%%%%%%%%%%%%%%%%%%%%%%%%%%%%%
\subsection{The Macro Game}\label{sec:macro-game}
\noindent We represent the outer, macro game as a tuple:
\begin{align*}
    G_M = \left(
    \mathcal{N},
    \mathcal{S}_M,
    \{\mathcal{A}_{M,i}\}_{i\in\mathcal{N}},
    p_M,
    \{r_{M,i}\}_{i\in\mathcal{N}},
    \gamma_M
\right).
\end{align*}
The set of agents is $\mathcal{N}=\{1,\ldots,n\}$.  The state space in the macro game is $\mathcal{S}_M$.  The set $\mathcal{A}_{M,i}(s)$ are the feasible actions of agent $i$ in state $s$.  Let $a_t=\left(a_{1,t},\ldots,a_{n,t}\right)\in \prod_{i\in\mathcal N}\mathcal A_{M,i}(s_t)$ denote the joint macro action, where $t$ indexes macro game time;\footnote{In turn-based environments, inactive agents may be assigned a null action.} The macro game environmental dynamics are governed by a transition kernel so that $s_{t+1}\sim p_M(\cdot|s_{t},a_{t})$. The macro game reward function for agent $i$ is $r_{M,i}(s_{t},a_{t},s_{t+1})$.  Finally, the discount factor in the macro game is $\gamma_M\in[0,1)$.

At each time $t$, agent $i$ holds an allocation of $K$ transferable asset classes, say $\alpha_i^{(t)}=\left(\alpha_{i,1}^{(t)},\ldots,\alpha_{i,K}^{(t)}\right)\in\mathbb R_{\geq 0}^{K}$. Let $\alpha^{(t)}=\left(\alpha_1^{(t)},\ldots,\alpha_n^{(t)}\right)$ denote the joint allocation. We write $s_t^\alpha\in\mathcal{S}_M$ for a macro state with allocation $\alpha$. The superscript identifies the allocation component of the state: if the nonallocation components remain fixed while the allocation changes from $\alpha$ to $\alpha'$, we denote the resulting state by $s_t^{\alpha'}$.\footnote{We assume perfect monitoring of the current allocation and all bargaining-relevant public information. The stochastic-game state determines environmental transitions, but policies condition on agent information states containing the publicly monitored allocation, private observations, and any belief-state features used by the agent. To avoid additional notation, we suppress this distinction in the general presentation.}

Each agent samples actions in the macro game according to a policy so that $a_{i,t}\sim\pi_{M,i}\!\left(\cdot\mid s_t^\alpha\right)$. The environment then transitions to a new state and produces a reward for $i$.

%%%%%%%%%%%%%%%%%%%%%%%%%%%%%%%%%%%%%%%%%%%%%%%%%%%%%%%%%%%%%%%%%%%%%%
\subsection{The State Conditioned Bargaining Game}\label{sec:bargaining-game}
\noindent The macro action space contains an action that initiates bargaining. Selecting this action temporarily transfers control from the macro game to a bargaining game conditioned on the current macro state.  Thus, for each macro state $s_t^{\alpha}$ at which bargaining is initiated, we define a state-conditioned bargaining game, also represented as a tuple:
\begin{align*}
G_B(s_t^\alpha) = \left(\mathcal{N},
    \mathcal{S}_B(s_t^\alpha),
    \{\mathcal{A}_{B,i}(\cdot|s_t^{\alpha})\}_{i\in\mathcal{N}},
    p_B,
    \{r_{B,i}\}_{i\in\mathcal{N}},
    \gamma_B
\right).
\end{align*}
Here, we focus on the general requirements of this bargaining game; Section~\ref{sec:bargaining-protocol} specifies the particular protocol used in our experiments.

The set of agents $\mathcal{N}$ is shared with the macro game. The set of states in the bargaining game is $\mathcal{S}_B(s_t^\alpha)$. The initiating macro state supplies the strategic context for the bargaining game, including the incumbent allocation and all nonallocation state information relevant to the continuation of the macro game. A state of the bargaining game is written $s_{B,\tau} = \left(s_t^\alpha,\alpha_{B,\tau},h_\tau\right)$, where $\alpha_{B,\tau}$ is the current allocation during bargaining, $h_{\tau}$ records the current protocol phase, and $\tau$ indexes bargaining time.  Depending on the protocol, $h_\tau$ may record current proposer, pending proposals and their affected counterparties, responses, proposal counts, and/or remaining event budget. The initiating macro context $s_t^{\alpha}$ remains fixed during the bargaining episode, while $\alpha_{B,\tau}$ and $h_{\tau}$ evolve according to the agents' actions during bargaining.

Let $\mathcal F(s_t^\alpha)\subseteq\left(\mathbb R_{\geq0}^{K}\right)^n$ denote the set of allocations that can feasibly result from bargaining initiated at $s_t^\alpha$.\footnote{Dependence on the macro state allows for the preexisting allocation to constrain what future allocations are possible. In general, the environmental rules will determine which allocations are feasible. Reasonable conditions include things like no-debt, i.e. $\alpha'_{i,k}\geq0$ for every $i\in\mathcal N$ and $k\in\{1,\ldots,K\}$, and asset-by-asset conservation, $\sum_{i\in\mathcal N}\alpha'_{i,k}=\sum_{i\in\mathcal N}\alpha_{i,k}$ for every $k\in\{1,\ldots,K\}$.} 

Let $q(s_{B,\tau})$ denote the active proposer and let $C(s_{B,\tau})\subseteq\mathcal N$ denote the set of agents whose acceptance is required for the current proposal to become the current allocation.\footnote{For example, with simultaneous unanimous voting we may define the required voter set as $C(s_{B,\tau}) = \{j\in\mathcal{N}\backslash\{q(s_{B,\tau})\}|\alpha_j'\neq\alpha_j\}$.} Define the role-dependent bargaining action set as
\begin{align*}
\mathcal A_{B,i}(s_{B,\tau}|s_t^{\alpha})
=
\begin{cases}
\mathcal F_i(s_t^\alpha),
    & i=q(s_{B,\tau}),\\[3pt]
\{\textsc{accept},\textsc{reject}\},
    & i\in C(s_{B,\tau}),\\[3pt]
\{\varnothing\},
    & \text{otherwise},
\end{cases}
\end{align*}
where $\mathcal F_i(s_t^\alpha)\subseteq F(s_t^\alpha)$ is the set of proposals available to proposer $i$. Bargaining states evolve according to $p_B$, which captures the order of proposals and responses, the implementation of accepted reallocations, and the protocol's termination rules.  The discount factor in the bargaining game is $\gamma_B$.  We discuss bargaining game rewards, $r_{B,i}$, below.

Each agent samples actions in the state conditioned bargaining game according to a policy so that $a_{B,i,\tau}\sim\pi_{B,i}\!\left(\cdot\mid s_{B,\tau}\right)$. The bargaining game terminates at stopping time $T_B=\inf\left\{\tau|s_{B,\tau}\in\mathcal S_B^{\mathrm{term}}(s_t^\alpha)\right\}$, where $\mathcal S_B^{\mathrm{term}}(s_t^\alpha)$ denotes the set of terminal states of the bargaining game initiated at macro state $s_t^{\alpha}$. In general, we will require that $T_B < \infty$ almost surely.

%%%%%%%%%%%%%%%%%%%%%%%%%%%%%%%%%%%%%%%%%%%%%%%%%%%%%%%%%%%%%%%%%%%%%%
\subsection{Linking the Two Games}
\label{sec:game-linkage}
\noindent The macro and bargaining games are linked by initiation and return maps, denoted as $I_i(s_t^\alpha)$ and $R(s_{B,T_B})$, respectively. In general, we set
\begin{align*}
    I_i(s_t^\alpha) &= \left(s_t^\alpha,\alpha_{B,0},h_0\right)\\
    R(s_{B,T_B}) &= s_{t+1}^{\alpha_{B,T_B}}
\end{align*}
where $\alpha_{B,0} = \alpha$.\footnote{Note that the returned state is indexed forward by one time period; this is effectively an assumption that bargaining is instantaneous from the perspective of the macro game, i.e. that the initiate bargaining action is not more temporally costly than any other action.} For each possible initiating agent $i$, $I_i(\cdot)$ provides the bargaining game with an initial state.  Similarly, $R(\cdot)$ updates the state in the macro game with the (potentially) new allocation at bargaining termination, along with any additional information relevant to the state dimensions in the macro game.

Thus, given a measurable subset of macro game states, $S\subseteq\mathcal{S}_M$, the bargaining game induces a state-dependent macro transition kernel under the bargaining-policy profile $\pi_B$:
\begin{align*}
K_{\pi_B}
\left(
    S\mid s_t^\alpha
\right)
=
\Pr_{\pi_B,p_B}
\left(
    R(s_{B,T_B})\in S
    \mid
    s_{B,0}=I_i(s_t^\alpha)
\right).
\end{align*}
The state at which bargaining begins, along with the bargaining policies, determine the distribution over allocations from which the macro game resumes. For ordinary macro actions, state transitions are governed directly by $p_M$. For the initiate-bargaining action, $K_{\pi_B}$ supplies the corresponding state-transition distribution.

% %%%%%%%%%%%%%%%%%%%%%%%%%%%%%%%%%%%%%%%%%%%%%%%%%%%%%%%%%%%%%%%%%%%%%%
% \subsection{Agent Objectives}\label{sec:training-objectives}
% \noindent The objective of agent $i$ is to learn policies that maximize its expected discounted returns in the macro and bargaining games:
% \begin{align*}
% J_{M,i}(\pi_i|\pi_{-i})
% &=
% \mathbb{E}_{\pi,p_M,p_B}
% \left[
% \sum_{t=0}^{T-1}\gamma_M^t r_{M,i}(s_t,a_{t},s_{t+1})
% \right]\\
% J_{B,i}(\pi_i|\pi_{-i})
% &=
% \mathbb{E}_{\pi,p_B}
% \left[
% \sum_{t=0}^{T_B-1}\gamma_B^{\tau} r_{B,i}(s_{B,\tau},a_{B,\tau},s_{B,t+1})
% \right],
% \end{align*}
% where $\pi_i = (\pi_{M,i},\pi_{B,i})$, $\pi = \{\pi_{M,1},\hdots,\pi_{M,n},\pi_{B,1},\hdots,\pi_{B,n}\}$, and $\pi_{-i}$ denotes the policies of the other agents, with $i$ excluded.

%%%%%%%%%%%%%%%%%%%%%%%%%%%%%%%%%%%%%%%%%%%%%%%%%%%%%%%%%%%%%%%%%%%%%%
\subsection{An Allocation-Sensitive Value Bridge}
\label{sec:value-bridge}
\noindent We treat the value of asset exchanges during bargaining as endogenous to the surrounding control problem.\footnote{This is motivated by the difficulty of formulating general utility functions for asset holding; even a simple rule like `more is better' is not universally applicable, and indeed is not necessarily true in the Catan environment we consider below.} The same transfer may have different values in different macro states or under different macro policies.

To deal with this, we use the macro game state-value difference before and after bargaining as a \emph{value bridge}: macro-game returns train a macro game state value function, and changes in that provide rewards during bargaining. Specifically, for a fixed policy profile $\pi = \{\pi_{M,1},\hdots,\pi_{M,n},\pi_{B,1},\hdots,\pi_{B,n}\}$, define agent $i$'s macro state value as
\begin{align*}
V_{M,i}^{\pi}&(s)=
\mathbb E_{\pi,p_M,p_B}
\left[
    \left.
    \sum_{\ell=0}^{T-t-1}
    \gamma_M^\ell
    r_{M,i}(s_{t+\ell},a_{t+\ell},s_{t+\ell+1})
    \right|
    s_t=s
\right].
\end{align*}
If bargaining changes the allocation from $\alpha$ to $\alpha'$ then, relative to disagreement, the change in state value of the proposed reallocation is
\begin{align*}
A_{B,i}^{\pi}
\left(
    s_t^\alpha,
    s_t^{\alpha'}
\right)
=
V_{M,i}^{\pi}
\left(
    s_t^{\alpha'}
\right)
-
V_{M,i}^{\pi}
\left(
    s_t^\alpha
\right).
\end{align*}
This is the ideal continuation-value contrast associated with moving from one allocation to another. We seek to provide this quantity to the bargaining policy as a reward.% for an implemented reallocation.

Learning the value of asset exchange via its impact on the macro game is a natural choice but does imply that the bargaining policy faces a credit-assignment problem. A reallocation may influence environmental rewards only after many subsequent macro decisions, a potentially sparse and high-variance learning signal. In high-dimensional state representations, a bargain might change only a small subset of a critic's inputs. Without management of how the consequences of those changes are represented, the full-state value difference may be too small or noisy to provide a useful learning signal.

We therefore construct a surrogate: an allocation-sensitive auxiliary state value function with a restricted state representation denoted $C_{\alpha,i}^{\psi}\left(\psi_i(s_t^\alpha)\right)$, where $\psi_i(\cdot)$ projects the macro state onto a lower-dimensional set of features selected to represent the strategic consequences of asset ownership for agent $i$.

If bargaining is initiated at $s_t^\alpha$ and terminates with an accepted allocation $\alpha'$ we can use the auxiliary state value function as a learned surrogate for the ideal continuation-value contrast.  Thus, define
\begin{align*}
% &A_{B,i}^{\pi_M}
% \left(
%     s_t^\alpha,
%     s_t^{\alpha'}
% \right)\approx
% C_{\alpha,i}^{\pi}
% \left(
%     \psi_i(s_t^{\alpha'})
% \right)
% -
% C_{\alpha,i}^{\pi}
% \left(
%     \psi_i(s_t^\alpha)
% \right)\\
% &\hspace{60mm}\equiv \Delta_{\alpha,i}^{\pi}
% \left(
%     s_t^\alpha,
%     s_t^{\alpha'}
% \right).
\Delta_{\alpha,i}^{\pi}
\left(
    s_t^\alpha,
    s_t^{\alpha'}
\right) \equiv
C_{\alpha,i}^{\pi}
\left(
    \psi_i(s_t^{\alpha'})
\right)
-
C_{\alpha,i}^{\pi}
\left(
    \psi_i(s_t^\alpha)
\right).
\end{align*}
This is our value bridge. Given this, we specify the following contribution to the bargaining game rewards:
\begin{align*}
    r_{B,i}&(s_{B,\tau},a_{B,\tau},s_{B,\tau+1})= \mathbf{1}\{s_{B,\tau+1}\in S_B^{\text{term}}(s_t^{\alpha})\}\Delta_{\alpha,i}^{\pi}\left(s_t^\alpha,R(s_{B,\tau+1})\right).
\end{align*}
Because this construction depends only on the projected state, $\psi_i(s)$, its difference should be interpreted as an approximate, macro policy-aligned shaping signal rather than the full causal effect of a reallocation.\footnote{This also differs from classical potential-based reward shaping. In particular, this value bridge is learned concurrently rather than held fixed. We consequently do not claim the standard policy-invariance guarantee associated with potential-based shaping. The empirical question is instead whether the allocation-sensitive bridge produces policies whose reallocations improve independently measured macro-game outcomes.}

The macro policy acts in the outer stochastic game and initiates the bargaining game when appropriate. The bargaining policies propose and evaluate reallocations. When an allocation is implemented, the auxiliary resource state value function converts the resulting change in policy-relevant state into an immediate post-bargaining learning signal, and the terminal bargaining state determines the macro state from which play resumes.  We depict this architecture in Figure \ref{fig:architecture} in Appendix \ref{apndx:aux-loss}.

%%%%%%%%%%%%%%%%%%%%%%%%%%%%%%%%%%%%%%%%%%%%%%%%%%%%%%%%%%%%%%%%%%%%%%
\subsection{Reward Components}
\noindent We provide the state value function, $V_{M,i}^{\pi}(\cdot)$, the full returns derived from $r_{M,i}(\cdot)$ during training. The allocation-sensitive auxiliary state value function used in the value bridge is trained on a separate reward channel containing $r_{M,i}$ plus additional potential-based reward shaping. For a stored macro transition, let $\Phi_{\alpha,i}(\cdot)$ denote an asset-use potential evaluated from agent $i$'s asset allocation related to macro game actions that become possible or impossible depending on asset allocation.  The allocation-sensitive auxiliary state value function reward is%For a stored macro transition, let $\Phi_{i,t}^{-}$ and $\Phi_{i,t}^{+}$ denote asset-use potentials evaluated from agent $i$'s asset holdings immediately before and after an environment action. The auxiliary reward is%Let $d_t=1$ when the transition is stored as an episode boundary, and zero otherwise. The auxiliary reward is
\begin{align*}
%F_{i,t}
% &=\beta\left[\gamma_M(1-d_t)\Phi_{i,t}^{+}-\Phi_{i,t}^{-}\right],\\
%&=\beta\left[\gamma_M\mathbf{1}\{t\neq T\}\Phi_{i,t}^{+}-\Phi_{i,t}^{-}\right],\\
%
%r_{\alpha,i,t}&=r_{M,i}(s_t,a_t,s_{t+1})+F_{i,t}%,\qquad \beta=0.2,
r_{M,i}^{(\alpha)}&(s_t,a_t,s_{t+1}) = r_{M,i}(s_t,a_t,s_{t+1}) + \beta[\gamma_M\Phi_{\alpha,i}(s_{t+1}) - \Phi_{\alpha,i}(s_t)].
\label{eq:auxiliary-reward}
\end{align*}
This does not impose fixed utilities or exogenous prices on the transferable assets.  The restricted input makes changes in the state dimensions controlled by the bargaining policy salient to the bargaining reward. Its task-return component is endogenous to the macro game, while the shaping potential supplies an inductive bias toward allocations that enable macro actions.

The auxiliary return, regression loss, and target construction are given in Appendix~\ref{apndx:aux-loss}.

%%%%%%%%%%%%%%%%%%%%%%%%%%%%%%%%%%%%%%%%%%%%%%%%%%%%%%%%%%%%%%%%%%%%%%
\section{Environment and Training}
\label{sec:training}
\noindent We instantiate the task–bargaining framework in the popular board game Settlers of Catan, where resource exchanges have state-dependent value and require another player’s consent.

%%%%%%%%%%%%%%%%%%%%%%%%%%%%%%%%%%%%%%%%%%%%%%%%%%%%%%%%%%%%%%%%%%%%%%
\subsection{Catan Environment and Bargaining Protocol}
\label{sec:implemented-protocol}
\label{sec:protocol}% Alias for the inherited Introduction cross-reference.
\label{sec:bargaining-protocol}
\noindent The environment is a four-player implementation of Settlers of Catan with five asset classes and a ten-victory-point game completion threshold. Asset allocations are publicly observable while other cards held by agents are private. %Agent turn order is randomized between games. %Resource hands are visible to the policies; unplayed development-card identities remain private. Turn-order randomization changes agent positions across games.%This observation convention matters: the results concern the implemented visible-resource variant, not an experiment with fully hidden resource inventories. Turn-order randomization changes the focal player's initial placement position across games.

The macro policy controls all non-bargaining game actions including the initiation of bargaining. At most one bargaining game may be initiated per player turn; these bargaining games have a ten-event limit and the initiating agent is the proposer. Allocation offers specify a target for the proposal (an agent or the heuristic Catan bank that trades assets at fixed rates) and separate give and receive bundles; agents may accept the proposal or counteroffer to the proposer. The first accepted exchange executes and ends the bargaining game. Other termination conditions include voluntary termination and exhaustion of the event budget. %Thus, the evaluated implementation is a targeted-offer instance of embedded bargaining, rather than a simultaneous reallocation requiring unanimous approval from all three other players.

%%%%%%%%%%%%%%%%%%%%%%%%%%%%%%%%%%%%%%%%%%%%%%%%%%%%%%%%%%%%%%%%%%%%%%
\subsection{Learning Architecture}
\noindent We train agents with PPO~\cite{schulman2017proximal} and generalized advantage estimation~\cite{schulman2016high}. The macro policy and primary critic encode the agent’s information state, which combines public game information, the agent’s private information, and belief-state features for hidden opponent information. The allocation-sensitive auxiliary state value function used in the value bridge uses a separate low-dimensional representation emphasizing resource holdings, public player status, and construction opportunities while omitting board geometry. The bargaining network encodes participants, pending and recent offers, and strategic context, and produces a structured proposal through conditionally masked categorical action heads. The macro policy, primary critic, and allocation-sensitive critic have separate parameters, whereas the bargaining actor and critic share an encoder. Architectural dimensions and optimization settings are reported in Appendix \ref{apndx:arch} and \ref{apndx:hypp}.

%%%%%%%%%%%%%%%%%%%%%%%%%%%%%%%%%%%%%%%%%%%%%%%%%%%%%%%%%%%%%%%%%%%%%%
\subsection{Reward Channels and Auxiliary Critic Training}
\label{sec:reward-channels}
\noindent The macro game reward function rewards only changes in victory points; crossing the ten-point threshold gives a reward of 10 in place of the ordinary point increment. The macro policy update uses advantages constructed from this macro game reward.%The evaluated recipe has no additional negotiation-attempt cost or failed-negotiation penalty. The macro actor uses advantages from this game-reward channel.

%Potential-based reward shaping supplies persistent support to the allocation-sensitive auxiliary state value function used in the value bridge. The potential encodes progress toward resource-enabled game actions but contains no prescribed exchange values or bargaining strategy. It is added to the allocation-sensitive auxiliary state value function reward channel, but not the macro game critic's channel. 

An executed exchange yields a normalized and clipped value bridge reward based on the allocation-sensitive auxiliary critic’s pre/post-bargaining difference; unsuccessful bargaining games and intermediate bargaining actions receive no reward. Full information on the reward structure is in Appendix \ref{apndx:rewards}.

% %%%%%%%%%%%%%%%%%%%%%%%%%%%%%%%%%%%%%%%%%%%%%%%%%%%%%%%%%%%%%%%%%%%%%%
% \subsection{Data Collection}
% \noindent We train using a league-play structure inspired by \cite{vinyals2019grandmaster} in which a single learning agent faces opponents drawn from previous frozen snapshots of the learning agent. Only the designated learning agent contributes trajectories to be used for training updates.  Collection details are in Appendix \ref{apndx:collection}.

% Opponents are drawn from the league run's training population, described below. The league additionally includes a low-probability uniform-legal macro controller; this is a random reference policy, not a human bargaining heuristic. %Both actors are trained with PPO~\cite{schulman2017proximal}, using generalized advantage estimation~\cite{schulman2016high}. The macro actor, primary game critic, and resource critic have disjoint parameter sets and separate AdamW optimizers; the bargainer actor and critic share an encoder and optimizer. 

%%%%%%%%%%%%%%%%%%%%%%%%%%%%%%%%%%%%%%%%%%%%%%%%%%%%%%%%%%%%%%%%%%%%%%
\subsection{Self-Play League Training}
\label{sec:league}
\noindent We train via self-play using a league inspired by \citet{vinyals2019grandmaster} containing frozen historical policies and specialized exploiters. Opponents are sampled using prioritized fictitious self-play, and their macro and bargaining components may be drawn independently to increase strategic diversity. Full league composition, snapshot admission, and sampling procedures appear in Appendix \ref{apndx:league}.

%%%%%%%%%%%%%%%%%%%%%%%%%%%%%%%%%%%%%%%%%%%%%%%%%%%%%%%%%%%%%%%%%%%%%%
\section{Results and Discussion}
\label{sec:results}
\noindent We provide results from two independently seeded runs of prioritized fictitious self-play that share the task, architecture, and reward-bridge recipe, referred to as training league runs below. We first ask whether complete hierarchies improve during league training. We then use policy swaps to identify whether any performance gain is attributable to the macro policy or bargainer, characterize how bargaining behavior changes, and evaluate whether the allocation-sensitive value bridge is necessary for learning. Our general approach will be to compare macro-bargaining policy pairs at various numbers of training parameter updates; we refer to the policy available after $N$ updates as the update-$N$ policy. Secondary analyses of initial placement, game duration, reward magnitudes, and early development failures appear in Appendices~\ref{apndx:placement}, \ref{sec:game-duration}, \ref{sec:reward-scales}, and~\ref{sec:barg-fail}.

%, panels

\begin{figure}[t]
\centering
\includegraphics[width=0.85\textwidth]{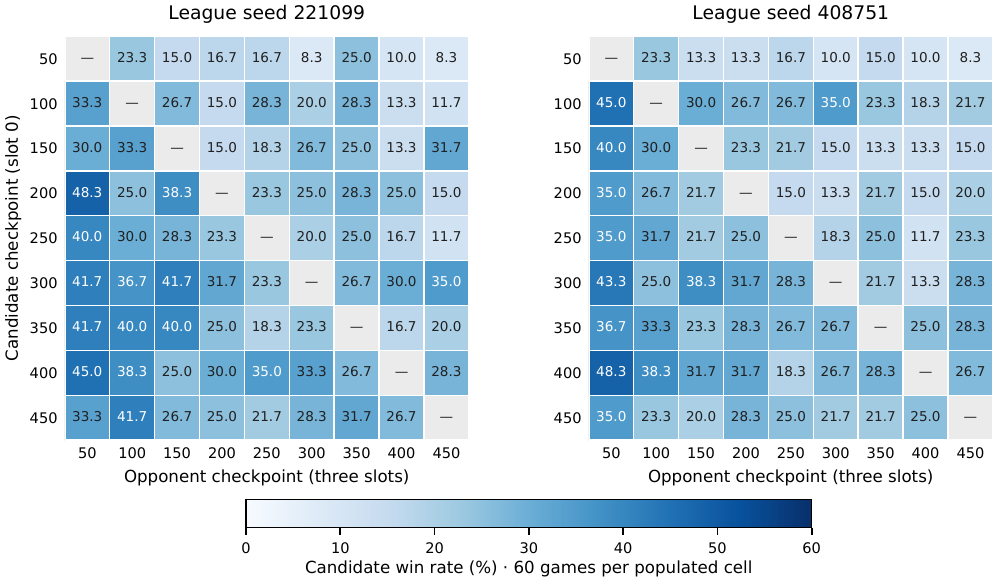}
\caption{The two panels above are two independent league runs, with the same opponents and seeds within each run. Each panel depicts a completed PFSP league tournament with 72 ordered checkpoint matchups and 8,640 games in total. Each populated cell reports the candidate's win rate in percent over 60 games against three copies of the column checkpoint. Rows and columns both denote complete hierarchies. The 12.4- and 9.0-point gains reported below are paired differences over the 256 shared games per cell (update-450 minus update-50 agent on identical boards and dice) with bootstrap intervals over games.} %Gray diagonal cells were not evaluated. The two panels share a color scale; no unmeasured cells are interpolated.}
\label{fig:league-performance}
\end{figure}

%%%%%%%%%%%%%%%%%%%%%%%%%%%%%%%%%%%%%%%%%%%%%%%%%%%%%%%%%%%%%%%%%%%%%%
\subsection{Performance of the Complete Hierarchy}
\label{sec:rq1}
\noindent We compare the update-50 and update-450 agents against the same intermediate opponents within each league run. In league run 221099, win rate increases from 16.4\% to 28.8\%, a paired gain of 12.4 percentage points with 95\% confidence interval of [5.5,19.5]. In league run 408751, win rate increases from 14.5\% to 23.6\%, a gain of 9.0 points with interval [2.6,15.5]. Thus, both realized training league runs improve against their respective common opponent sets.  See Table~\ref{tab:performance} in Appendix \ref{apndx:results}.

The complete checkpoint tournaments show that performance generally rises through updates 300--400 before plateauing; full matchup matrices appear in Figure \ref{fig:league-performance}. These comparisons establish within-league run progress, but do not imply monotonic improvement at every checkpoint or measure generalization beyond the trained opponent populations.

%%%%%%%%%%%%%%%%%%%%%%%%%%%%%%%%%%%%%%%%%%%%%%%%%%%%%%%%%%%%%%%%%%%%%%
\subsection{Attributing Improvement to the Bargainer}
\label{sec:swap}

\begin{table}[t]
\caption{Paired policy-swap effects: within-episode win-rate differences of the evaluated seat in percentage points with 95\% paired bootstrap intervals (256 pairs per cell). Every bargainer contrast excludes zero; every macro policy contrast includes it.}
\label{tab:swap-effects}
\centering
\footnotesize
\setlength{\tabcolsep}{4pt}
\fittext{%
\begin{tabular}{@{}llllll@{}}
\toprule
Contrast & & 221099, Panel A & 221099, Panel B & 408751, Panel A & 408751, Panel B\\
\midrule
learned vs.\ random bargainer & C4 $-$ C5 & $+21.1\;[16.0,26.6]$ & $+23.4\;[18.0,28.9]$ & $+19.5\;[14.5,24.6]$ & $+25.8\;[20.3,31.2]$\\
bargainer U50$\to$U400, late macro policy & C4 $-$ C3 & $+11.7\;[6.6,16.8]$ & $+12.9\;[7.0,18.8]$ & $+8.2\;[2.7,13.7]$ & $+14.8\;[9.0,20.7]$\\
bargainer U50$\to$U400, early macro policy & C2 $-$ C1 & $+9.0\;[3.5,14.8]$ & $+8.6\;[3.1,14.1]$ & $+6.3\;[0.8,11.7]$ & $+10.2\;[5.1,15.6]$\\
macro policy U50$\to$U400, early bargainer & C3 $-$ C1 & $-4.3\;[-9.4,0.8]$ & $-0.8\;[-5.9,3.9]$ & $-0.8\;[-5.9,4.3]$ & $-5.5\;[-11.3,0.4]$\\
macro policy U50$\to$U400, late bargainer & C4 $-$ C2 & $-1.6\;[-7.8,5.1]$ & $+3.5\;[-2.3,9.4]$ & $+1.2\;[-5.1,7.8]$ & $-0.8\;[-7.4,5.9]$\\
interaction & (C4$-$C3)$-$(C2$-$C1) & $+2.7\;[-5.1,10.2]$ & $+4.3\;[-2.3,11.3]$ & $+2.0\;[-5.9,9.8]$ & $+4.7\;[-2.3,12.5]$\\
\bottomrule
\end{tabular}}
\end{table}

\noindent The checkpoint tournaments vary the macro policy and bargainer together. To identify which component accounts for the observed improvement, we cross the update-50 and update-400 policies from each league run and add a random-bargainer baseline. This produces five conditions: ($C1=(M_{50},B_{50})$), ($C2=(M_{50},B_{400})$), ($C3=(M_{400},B_{50})$), ($C4=(M_{400},B_{400})$), and ($C5=(M_{400},B_{\mathrm{random}})$). Each condition plays 256 paired games against both a same-league run update-400 opponent panel and a mixed-strength cross-league run panel. 

Table~\ref{tab:swap-effects} reports the paired contrasts. Across both league runs and opponent panels, replacing the early bargainer with the late bargainer increases win rate by 6.3 to 14.8 percentage points, with every paired 95\% confidence interval excluding zero. Replacing the late bargainer with a random one reduces win rate by 19.5 to 25.8 points. By contrast, replacing the early macro policy with the late one changes win rate by -5.5 to 3.5 points, and every corresponding interval includes zero; the estimated policy interactions are likewise small and uncertain. Thus, within the resolution of this experiment, the evaluated improvement between updates 50 and 400 is attributable to the bargainer, while the later macro policy provides no detectable additional win-rate advantage.  Raw win-rates are available in Appendix \ref{apndx:results}.

%%%%%%%%%%%%%%%%%%%%%%%%%%%%%%%%%%%%%%%%%%%%%%%%%%%%%%%%%%%%%%%%%%%%%%
\subsection{Emergent Bargaining Behavior}
\label{sec:rq2}
\label{sec:rq3}
We compare agent bargaining behavior at updates 50 and 450 against common opponents. In the two league runs, the fraction of initiated sessions that execute an exchange rises from 58.8\% to 69.3\% and from 57.1\% to 72.1\%, even as initiations per game decline slightly. The later policies therefore convert bargaining attempts into agreements more effectively rather than simply initiating negotiation more often.

Bargaining also shifts toward strategic counterparties. Player exchanges per game increase from 4.4 to 8.5 and from 4.4 to 9.2, while bank exchanges remain approximately constant. Consequently, the bank's share of executed exchanges falls from approximately 60\% to 42\%. Counteroffers become less frequent but more likely to be accepted: counteroffers per game fall from 19.8 to 14.5 and from 23.4 to 16.1, while acceptance increases from 7.6\% to 9.0\% and from 7.0\% to 8.4\%. Paired policy-swap games reproduce these behavioral differences when the macro policy is held fixed, attributing them to the bargainer rather than to changes in macro control.%; detailed results appear in Appendix~\ref{app}.

These descriptive patterns are economically recognizable but are not prescribed by the reward design: neither the shaping potential nor the completion bonus specifies an agreement rate, counteroffer frequency, or division of trade between the bank and other players. Their joint emergence through self-play, together with the policy-swap results, indicates that the bargainer learns a more selective and effective use of bargaining.

%%%%%%%%%%%%%%%%%%%%%%%%%%%%%%%%%%%%%%%%%%%%%%%%%%%%%%%%%%%%%%%%%%%%%%
\subsection{Value-Bridge Ablation}
\label{sec:ablation}
\label{sec:historical-collapse}
We test this in a separate six-victory-point experiment (Appendix~\ref{sec:eval-design}) in which three bridge-trained controls are compared with single-seed arms whose bargainer is rewarded with the full-state critic's pre/post-bargaining difference or with a completion reward alone.

The value bridge-trained controls remain selective: their training agreement rates are 46\%--49\% by update 50 and rise to 57\%--62\% by update 150. By contrast, both ablations converge toward near-universal agreement. The no-bridge agent executes almost every initiated bargain from update 20 onward, while the full-state agent reaches agreement in 94\%--98\% of attempts by updates 40--80. Without an allocation-sensitive signal, the completion incentive rewards agreement without distinguishing beneficial from harmful exchanges and the bargaining policy collapses toward near-universal acceptance.
%Earlier unmatched development runs exhibited the opposite collapse toward near-zero agreement under different residual incentives; we report these diagnostic histories in Appendix \ref{sec:barg-fail}.

Matched evaluations (Table~\ref{tab:ablation}) show a corresponding performance loss. Against three copies of a value bridge-trained control at the same update, an independently trained value bridge agent wins 25.4\%--27.3\% of games, whereas the completed full-state and no-value bridge ablations win 8.6\%--11.7\%. Replacing either ablation's trained bargainer with a random bargainer changes win rate by only -1.6 to 2.3 percentage points, with every paired confidence interval including zero; thus, these evaluations detect no advantage of the ablation bargainers over random bargaining. Together, the results provide causal evidence, conditional on the evaluated runs, that the allocation-sensitive value bridge is important for learning selective and useful bargaining.% Additional training diagnostics and historical failure modes appear in Appendix~\ref{app}.

\begin{table}[t]
\caption{Six-point ablation: win rate of the evaluated seat against three copies of control seed 957223 at the same update (256 games per cell, Wilson 95\% intervals), and the paired difference between the arm's own bargainer and a random bargainer.}
\label{tab:ablation}
\centering
\footnotesize
\setlength{\tabcolsep}{3pt}
\fitcolumn{%
\begin{tabular}{@{}llll@{}}
\toprule
Evaluated seat & Update & Win rate \% & Own $-$ random bargainer\\
\midrule
control seed 534875 (bridge) & 50 & 25.4 $[20.4,31.1]$ & ---\\
control seed 534875 (bridge) & 100 & 27.3 $[22.2,33.1]$ & ---\\
full-state arm & 50 & 8.6 $[5.7,12.7]$ & $-1.6\;[-6.2,3.1]$\\
no-bridge arm & 50 & 10.5 $[7.4,14.9]$ & $+1.6\;[-3.1,6.2]$\\
no-bridge arm & 100 & 11.7 $[8.3,16.2]$ & $+2.3\;[-2.7,7.4]$\\
\bottomrule
\end{tabular}}
\end{table}

%The raw learned value differences are substantially larger than the immediate PBRS increments during league training, although this magnitude comparison is descriptive because shaping helps train the critic that produces those differences (Appendix \ref{sec:reward-scales}).

%%%%%%%%%%%%%%%%%%%%%%%%%%%%%%%%%%%%%%%%%%%%%%%%%%%%%%%%%%%%%%%%%%%%%%
\subsection{Value-Bridge vs Potential Based Reward Shaping}
\label{sec:pbrs}
\noindent A bargainer rewarded with the change in the shaping potential alone (PBRS-only) stands in for a hand-designed valuation, available only because Catan's construction costs are fixed and known; the learned signal of the value bridge keeps pace with it and is ahead of it at update 250, even when the value bridge is trained without PBRS.  To assess this, we conducted an ablation in which we trained agents providing only PBRS to the bargaining policy and a second ablation in which we provided a value bridge trained without PBRS.  We provide results in Tables \ref{tab:tenpoint} and \ref{tab:bswap}.  Table~\ref{tab:tenpoint} is a whole-hierarchy comparison: each agent plays with its own macro policy and its own bargaining policy; the results here suggest that the value bridge trained without PBRS outperforms using only PBRS at the end of the training run. Table~\ref{tab:bswap} holds the macro policy fixed at the league run's update-400 macro policy and pairs it with each bargaining policy in turn on the same boards.  These results show that a strong macro policy paired with a bargaining policy trained using the value bridge wins more frequently than when paired with a bargaining policy trained only with PBRS.

Paired against the league run's own agent on identical boards, the bridge without PBRS is level with it at every checkpoint on run 408751 and at three of five on run 221099, where it is ahead at update 100 ($+7.8$, $[2.3,13.3]$) and behind at update 200 ($-7.8$, $[-14.1,-1.6]$); at update 250 it is level on both runs ($-3.9$, $[-10.5,2.7]$ and $-2.0$, $[-8.2,4.3]$). The PBRS-only bargainer is level through update 200 and falls behind at update 250 ($-6.2$, $[-12.9,0.4]$ and $-7.4$, $[-12.9,-2.0]$). Inside the fixed update-400 macro policy the PBRS-only bargainer is again behind the co-trained bargainer ($-4.3$, $[-10.2,1.6]$ and $-9.4$, $[-15.2,-3.5]$), while the bridge without PBRS is level ($+5.1$, $[-0.4,10.5]$ and $-5.5$, $[-11.7,0.8]$).

\begin{table}[h]\centering\footnotesize
\caption{Ten-point ablation, whole hierarchies: win rate of the evaluated seat on the 256 cross-run boards against the other league run's update-150, 300 and 400 agents (league run 221099 / 408751). One seed per ablation; paired differences against the league run's own agent are given in the text.}
\label{tab:tenpoint}
% \setlength{\tabcolsep}{3pt}
% \resizebox{\ifdim\width>\textwidth\textwidth\else\width\fi}{!}{%
\begin{tabular}{ll}
\toprule
Evaluated hierarchy, update & Win rate (221099 / 408751) \\
%& Paired vs baseline (L1 / L2) & Learned $-$ random (L1 / L2) & Cards \\
\midrule
% League agent (bridge with PBRS), 50 & 17.2\% / 18.8\% \\%& -- & -- & -- \\
% League agent (bridge with PBRS), 100 & 14.1\% / 18.8\% \\%& -- & $+9.8$ / $+14.8$ & 0.88 \\
League agent (bridge with PBRS), 150 & 16.4\% / 19.5\% \\%& -- & $+13.7$ / $+17.6$ & 0.94 \\
League agent (bridge with PBRS), 200 & 26.2\% / 21.9\% \\%& -- & $+22.3$ / $+18.4$ & 1.03 \\
League agent (bridge with PBRS), 250 & 28.1\% / 23.8\% \\%& -- & $+24.2$ / $+20.3$ & 1.13 \\
\midrule
% \textbf{PBRS-only} ($\dphi$ reward), 50 & 17.6\% / 18.4\% \\%& $+0.4$ \ci{-5.5}{+6.2} / $-0.4$ \ci{-6.2}{+5.5} & $+13.7$ / $+13.7$ & 1.25 \\
% \textbf{PBRS-only} ($\dphi$ reward), 100 & 19.1\% / 21.1\% \\%& $+5.1$ \ci{0.0}{+10.5} / $+2.3$ \ci{-3.5}{+8.6} & $+15.6$ / $+15.2$ & 1.11 \\
\textbf{PBRS-only} ($\dphi$ reward), 150 & 22.3\% / 21.9\% \\%& $+5.9$ \ci{-0.4}{+12.1} / $+2.3$ \ci{-3.9}{+8.6} & $+19.9$ / $+18.0$ & 0.99 \\
\textbf{PBRS-only} ($\dphi$ reward), 200 & 24.6\% / 23.0\% \\%& $-1.6$ \ci{-7.8}{+4.7} / $+1.2$ \ci{-4.7}{+7.0} & $+20.7$ / $+17.2$ & 0.90 \\
\textbf{PBRS-only} ($\dphi$ reward), 250 & 21.9\% / 16.4\% \\%& $-6.2$ \ci{-12.9}{+0.4} / $-7.4$ \ci{-12.9}{-2.0} & $+18.8$ / $+12.5$ & 0.88 \\
% \textbf{Bridge without PBRS}, 50 & 17.2\% / 16.0\% \\%& $+0.0$ \ci{-5.5}{+5.5} / $-2.7$ \ci{-8.2}{+2.7} & $+13.3$ / $+13.7$ & 1.06 \\
% \textbf{Bridge without PBRS}, 100 & 21.9\% / 19.1\% \\%& $+7.8$ \ci{+2.3}{+13.3} / $+0.4$ \ci{-5.1}{+5.9} & $+19.5$ / $+15.2$ & 0.87 \\
\textbf{Bridge without PBRS}, 150 & 19.9\% / 20.3\% \\%& $+3.5$ \ci{-2.3}{+9.4} / $+0.8$ \ci{-5.1}{+6.6} & $+16.0$ / $+15.6$ & 0.91 \\
\textbf{Bridge without PBRS}, 200 & 18.4\% / 19.9\% \\%& $-7.8$ \ci{-14.1}{-1.6} / $-2.0$ \ci{-7.8}{+3.9} & $+14.5$ / $+17.6$ & 0.96 \\
\textbf{Bridge without PBRS}, 250 & 24.2\% / 21.9\% \\%& $-3.9$ \ci{-10.5}{+2.7} / $-2.0$ \ci{-8.2}{+4.3} & $+20.3$ / $+17.2$ & 1.09 \\
\bottomrule
\end{tabular}%}
\end{table}

\begin{table}[h]\centering\footnotesize
\caption{Ten-point ablation, bargainer swap: each league run's update-400 macro policy with the named bargainer, same boards and opponents as Table~\ref{tab:tenpoint} (league run 221099 / 408751). The update-400 row is C4 of Section~\ref{sec:swap}.}
\label{tab:bswap}
% \setlength{\tabcolsep}{3pt}
% \resizebox{\ifdim\width>\textwidth\textwidth\else\width\fi}{!}{%
\begin{tabular}{lcc}
\toprule
Bargainer inside the update-400 macro policy & Win rate (221099 / 408751) \\%& Panel B paired vs paper's bargainer \\%& Panel A win rate & Panel A paired vs paper's bargainer \\
% \midrule
% Random (C5) & 5.9\% / 2.3\% & -- & 2.0\% / 2.7\% & -- \\
% Paper's own, update 50 (C3) & 16.4\% / 13.3\% & -- & 11.3\% / 14.1\% & -- \\
% \midrule
% Paper's own, update 100 & 18.0\% / 19.1\% & -- & 14.1\% / 15.2\% & -- \\
% \textbf{PBRS-only}, update 100 & 16.0\% / 15.2\% & $-2.0$ \ci{-7.0}{+3.1} / $-3.9$ \ci{-9.4}{+1.6} & 12.1\% / 15.6\% & $-2.0$ \ci{-7.0}{+2.7} / $+0.4$ \ci{-5.1}{+5.5} \\
% \textbf{Bridge without PBRS}, update 100 & 16.4\% / 16.0\% & $-1.6$ \ci{-7.0}{+3.9} / $-3.1$ \ci{-9.0}{+2.7} & 14.8\% / 13.7\% & $+0.8$ \ci{-3.9}{+5.5} / $-1.6$ \ci{-6.2}{+2.7} \\
% \midrule
% Paper's own, update 150 & 21.9\% / 18.4\% & -- & 14.1\% / 15.6\% & -- \\
% \textbf{PBRS-only}, update 150 & 16.0\% / 16.8\% & $-5.9$ \ci{-10.9}{-0.8} / $-1.6$ \ci{-6.6}{+3.5} & 13.3\% / 15.6\% & $-0.8$ \ci{-5.5}{+3.9} / $+0.0$ \ci{-5.1}{+4.7} \\
% \textbf{Bridge without PBRS}, update 150 & 19.1\% / 15.6\% & $-2.7$ \ci{-8.2}{+2.7} / $-2.7$ \ci{-8.2}{+2.7} & 16.4\% / 15.2\% & $+2.3$ \ci{-2.3}{+7.0} / $-0.4$ \ci{-5.5}{+5.1} \\
% \midrule
% Paper's own, update 200 & 21.1\% / 20.7\% & -- & not run & -- \\
% \textbf{PBRS-only}, update 200 & 16.8\% / 18.8\% & $-4.3$ \ci{-9.8}{+1.2} / $-2.0$ \ci{-7.0}{+3.1} & not run & -- \\
% \textbf{Bridge without PBRS}, update 200 & 19.1\% / 18.8\% & $-2.0$ \ci{-8.2}{+4.3} / $-2.0$ \ci{-7.4}{+3.5} & not run & -- \\
\midrule
Own, update 250 & 21.5\% / 25.8\% \\%& -- \\%& not run & -- \\
\textbf{PBRS-only}, update 250 & 17.2\% / 16.4\% \\%& $-4.3$ \ci{-10.2}{+1.6} / $-9.4$ \ci{-15.2}{-3.5} \\%& not run & -- \\
\textbf{Bridge without PBRS}, update 250 & 26.6\% / 20.3\% \\%& $+5.1$ \ci{-0.4}{+10.5} / $-5.5$ \ci{-11.7}{+0.8} \\%& not run & -- \\
\midrule
Own, update 400 (C4) & 29.3\% / 28.1\% \\%& -- \\%& 23.0\% / 22.3\% & -- \\
\bottomrule
\end{tabular}%}
\end{table}

\noindent The signal provided by the value bridge is distinct from simply using PBRS.  To establish this, we analyzed executed trades in the update-400 swap games (both league runs, both opponent panels, 1{,}024 games).  We recorded, for every seat with a value bridge, the value bridge's change, the potential's change, and two counterfactual changes that freeze either the agent's information or the opponents' information in the value bridge's input. The evaluated agent took part in 15{,}214 trades and watched 29{,}023 from the side.  Results appear in Table~\ref{tab:VB_vs_PBRS} (Appendix~\ref{apndx:results}), and demonstrate that there is a relatively low correlation between the value bridge signal and PBRS across these trades, with sign disagreement in 29\% of them.

%%%%%%%%%%%%%%%%%%%%%%%%%%%%%%%%%%%%%%%%%%%%%%%%%%%%%%%%%%%%%%%%%%%%%%
\subsection{Interpretation and Limitations}
\label{sec:discussion}
%\noindent Together, the experiments support a coherent account of learned bargaining within a larger task. The learning agents improve against common opponents in both realized league league runs, and policy swaps attribute the evaluated improvement between updates 50 and 400 to the bargainer: later bargaining policies increase win rate, whereas later macro policies provide no detectable advantage in the tested matchups. Behavioral measurements show that these bargainers convert more bargaining proposals into agreements, rely more heavily on strategic counterparties, and make fewer but more successful counteroffers. The six-point ablation further provides evidence that this behavior depends on an allocation-sensitive learning signal: replacing the value bridge with a full-state value difference or completion incentive alone produces near-universal agreement and poor matched performance.

%\noindent These results demonstrate that economically recognizable bargaining behavior can emerge through task-oriented self-play without negotiation demonstrations, prescribed exchange prices, or hand-coded acceptance thresholds. The claim is not that the agents recover equilibrium bargaining strategies or human preferences. Rather, the learned bargainers organize proposals, responses, and counterpart selection in ways that improve independently measured task performance.

Several limitations bound this conclusion. The principal results come from two league runs; the ablations use one seed per arm and run to update 150 at six points and update 250 at ten points, short of updates 400--450, where the league agents reach their reported strength. Behavioral statistics are primarily descriptive, the random-bargainer baseline trades destructively rather than representing an absence of trade, and the evaluated opponents come from the trained populations rather than from established external agents or humans. The policy swaps also reveal no detectable improvement in the macro policy. A scripted-placement analysis identifies initial placement as an important remaining weakness, but does not establish absolute playing strength or distance from optimal play; full placement, duration, reward-scale, and historical training diagnostics appear in Appendices~\ref{apndx:placement}, \ref{sec:game-duration}, \ref{sec:reward-scales}, and~\ref{sec:barg-fail}.

%%%%%%%%%%%%%%%%%%%%%%%%%%%%%%%%%%%%%%%%%%%%%%%%%%%%%%%%%%%%%%%%%%%%%%
\section{Conclusion}
\label{sec:conclusion}
\noindent Two independently trained league runs show that agents can acquire useful and economically recognizable bargaining behavior through hierarchical self-play. Later hierarchies improve against common opponents, and paired policy swaps attribute the evaluated gains to the bargaining policy rather than to detectable changes in the macro policy. As training proceeds, agents convert more proposals into agreements, rely more heavily on strategic counterparties, and make fewer but more successful counteroffers. In a separate six-point experiment, replacing the allocation-sensitive value bridge with a full-state value difference or completion incentive alone produces near-universal agreement and substantially lower matched performance. At ten points, a bridge trained with no potential anywhere is level with the full agent at update 250, while a bargainer rewarded with the hand-designed potential alone keeps pace through update 200 and falls behind at update 250, significantly on one of the two runs. These results support the central framework: learn how resource allocations affect continuation in the surrounding task, and use that learned signal to train bargaining without demonstrations or prescribed exchange values.

%%%%%%%%%%%%%%%%%%%%%%%%%%%%%%%%%%%%%%%%%%%%%%%%%%%%%%%%%%%%%%%%%%%%%%
% Acknowledgments are removed for double-blind review; restore for camera-ready.
%\subsubsection*{Acknowledgments}
%The authors would like to thank the Milwaukee School of Engineering for supporting this research through computational resources and faculty guidance. This work was completed as part of the undergraduate research curriculum in the Department of Computer Science and Software Engineering.

\subsection*{AI use statement}
% REQUIRED for ICLR 2027 (does not count toward the page limit). Complete the
% disclosure categories listed in the ICLR 2027 AI Policy for Authors.
%An AI coding assistant helped devise batch job shell script to run experiments, helped to develop the initial python implementation of the methods explored here, provided a first draft of the Settlers of Catan environment implementation, and assisted with polishing the final paper draft. Method design, experimental setup, and interpretation of results were done exclusively by the authors.

In this work, we used generative AI tools to help implement methods: an AI coding assistant helped develop the initial Python implementation of the methods explored here and provided a first draft of the Settlers of Catan environment implementation; all generated code was reviewed, modified, and tested by the authors. Additionally, we used generative AI tools to write batch-job shell scripts for running experiments, to write analysis and plotting code over existing experiment records, to create and modify figures, to identify relevant literature and format references, and to edit parts of the paper for readability and LaTeX formatting. The theoretical framework, hypotheses investigated, experimental methodology, and interpretation of results were done exclusively by the authors.

We have reviewed all AI-assisted work: reported numbers were checked against the original experiment records, suggested references were verified against their published sources, and AI-suggested text was reviewed and revised by the authors. We take responsibility for the final content of this work, including text, claims or artifacts produced with the aid of generative AI.

%%%%%%%%%%%%%%%%%%%%%%%%%%%%%%%%%%%%%%%%%%%%%%%%%%%%%%%%%%%%%%%%%%%%%%
% References (natbib + BibTeX with iclr2027_conference.bst, placed before the appendix).
% Local checkout paths; the final fallback supports the existing Overleaf bundle.
\bibliographystyle{iclr2027_conference}
\bibliography{references}

@article{cao2025survey,
   title={Survey on Large Language Model-Enhanced Reinforcement Learning: Concept, Taxonomy, and Methods},
   ISSN={2162-2388},
   url={http://dx.doi.org/10.1109/TNNLS.2024.3497992},
   DOI={10.1109/tnnls.2024.3497992},
   journal={IEEE Transactions on Neural Networks and Learning Systems},
   author={Cao, Yuji and Zhao, Huan and Cheng, Yuheng and Shu, Ting and Chen, Yue and Liu, Guolong and Liang, Gaoqi and Zhao, Junhua and Yan, Jinyue and Li, Yun},
   volume={36},
   number={6},
   pages={9737--9757},
   year={2025} }

@article{rubinstein1982perfect,
  title={Perfect Equilibrium in a Bargaining Model},
  author={Ariel Rubinstein},
  journal={Econometrica},
  volume={50},
  number={1},
  pages={97--109},
  year={1982},
  DOI={10.2307/1912531},
  url={https://doi.org/10.2307/1912531}
}

@article{krishnaserrano,
  title={Multilateral Bargaining},
  author={Vijay Krishna and Roberto Serrano},
  journal={The Review of Economic Studies},
  volume={63},
  number={1},
  pages={61--80},
  year={1996},
  DOI={10.2307/2298115},
  url={https://doi.org/10.2307/2298115}
}

@phdthesis{thomas2003real,
  title={Real-time Decision Making for Adversarial Environments Using a Plan-based Heuristic},
  author={Robert Shaun Thomas},
  school={Northwestern University},
  year={2003},
  type={Ph.D. thesis}
}

@incollection{szita2010reinforcement,
  title={Monte-Carlo Tree Search in Settlers of Catan},
  author={Istv{\'a}n Szita and Guillaume Chaslot and Pieter H. M. Spronck},
  booktitle={Advances in Computer Games},
  editor={H. Jaap van den Herik and Pieter Spronck},
  series={Lecture Notes in Computer Science},
  volume={6048},
  pages={21--32},
  publisher={Springer},
  address={Berlin, Heidelberg},
  year={2010},
  DOI={10.1007/978-3-642-12993-3_3},
  url={https://doi.org/10.1007/978-3-642-12993-3_3}
}

@incollection{xenou2019deep,
  title={Deep Reinforcement Learning in Strategic Board Game Environments},
  author={Konstantia Xenou and Georgios Chalkiadakis and Stergos D. Afantenos},
  booktitle={Multi-Agent Systems: 16th European Conference, EUMAS 2018, Bergen, Norway, December 6--7, 2018, Revised Selected Papers},
  editor={Marija Slavkovik},
  series={Lecture Notes in Computer Science},
  volume={11450},
  pages={233--248},
  publisher={Springer},
  address={Cham},
  year={2019},
  DOI={10.1007/978-3-030-14174-5_16},
  url={https://doi.org/10.1007/978-3-030-14174-5_16}
}

@inproceedings{gendre2020playing,
  title={Playing Catan with Cross-Dimensional Neural Network},
  author={Quentin Gendre and Tomoyuki Kaneko},
  booktitle={Neural Information Processing: 27th International Conference, ICONIP 2020},
  editor={Haiqin Yang and Kitsuchart Pasupa and Andrew Chi-Sing Leung and James T. Kwok and Jonathan H. Chan and Irwin King},
  series={Lecture Notes in Computer Science},
  volume={12533},
  pages={580--592},
  publisher={Springer},
  address={Cham},
  year={2020},
  DOI={10.1007/978-3-030-63833-7_49},
  url={https://doi.org/10.1007/978-3-030-63833-7_49}
}

@misc{cuayahuitl2015strategic,
  title={Strategic Dialogue Management via Deep Reinforcement Learning},
  author={Heriberto Cuay{\'a}huitl and Simon Keizer and Oliver Lemon},
  year={2015},
  howpublished={NIPS Deep Reinforcement Learning Workshop},
  eprint={1511.08099},
  archivePrefix={arXiv},
  url={https://arxiv.org/abs/1511.08099}
}

@inproceedings{keizer2017evaluating,
  title={Evaluating Persuasion Strategies and Deep Reinforcement Learning methods for Negotiation Dialogue agents},
  author={Simon Keizer and Markus Guhe and Heriberto Cuay{\'a}huitl and Ioannis Efstathiou and Klaus-Peter Engelbrecht and Mihai Dobre and Alex Lascarides and Oliver Lemon},
  booktitle={Proceedings of the 15th Conference of the European Chapter of the Association for Computational Linguistics: Volume 2, Short Papers},
  pages={480--484},
  year={2017},
  publisher={Association for Computational Linguistics},
  address={Valencia, Spain},
  url={https://aclanthology.org/E17-2077/}
}

@article{fair2022human,
  title={Human-Level Play in the Game of Diplomacy by Combining Language Models with Strategic Reasoning},
  author={{Meta Fundamental AI Research Diplomacy Team (FAIR)}},
  journal={Science},
  volume={378},
  number={6624},
  pages={1067--1074},
  year={2022},
  DOI={10.1126/science.ade9097},
  url={https://doi.org/10.1126/science.ade9097}
}

@inproceedings{lewis2017deal,
  title={Deal or No Deal? End-to-End Learning of Negotiation Dialogues},
  author={Mike Lewis and Denis Yarats and Yann N. Dauphin and Devi Parikh and Dhruv Batra},
  booktitle={Proceedings of the 2017 Conference on Empirical Methods in Natural Language Processing},
  pages={2443--2453},
  year={2017},
  publisher={Association for Computational Linguistics},
  address={Copenhagen, Denmark},
  DOI={10.18653/v1/D17-1259},
  url={https://aclanthology.org/D17-1259/}
}

@inproceedings{cao2018emergent,
  title={Emergent Communication through Negotiation},
  author={Kris Cao and Angeliki Lazaridou and Marc Lanctot and Joel Z. Leibo and Karl Tuyls and Stephen Clark},
  booktitle={International Conference on Learning Representations},
  year={2018},
  eprint={1804.03980},
  archivePrefix={arXiv},
  primaryClass={cs.AI},
  url={https://arxiv.org/abs/1804.03980}
}

@inproceedings{foerster2018learning,
  title={Learning with Opponent-Learning Awareness},
  author={Jakob N. Foerster and Richard Y. Chen and Maruan Al-Shedivat and Shimon Whiteson and Pieter Abbeel and Igor Mordatch},
  booktitle={Proceedings of the 17th International Conference on Autonomous Agents and MultiAgent Systems},
  pages={122--130},
  year={2018},
  publisher={International Foundation for Autonomous Agents and Multiagent Systems},
  eprint={1709.04326},
  archivePrefix={arXiv},
  url={https://arxiv.org/abs/1709.04326}
}

@inproceedings{abdelnabi2024llm,
  title={Cooperation, Competition, and Maliciousness: LLM-Stakeholders Interactive Negotiation},
  author={Sahar Abdelnabi and Amr Gomaa and Sarath Sivaprasad and Lea Sch{\"o}nherr and Mario Fritz},
  booktitle={Advances in Neural Information Processing Systems},
  volume={37},
  pages={83548--83599},
  year={2024},
  DOI={10.52202/079017-2658},
  eprint={2309.17234},
  archivePrefix={arXiv},
  url={https://arxiv.org/abs/2309.17234}
}

@misc{fu2023improving,
  title={Improving Language Model Negotiation with Self-Play and In-Context Learning from AI Feedback},
  author={Yao Fu and Hao Peng and Tushar Khot and Mirella Lapata},
  year={2023},
  eprint={2305.10142},
  archivePrefix={arXiv},
  primaryClass={cs.CL},
  url={https://arxiv.org/abs/2305.10142}
}

@article{sutton1999between,
  title={Between MDPs and Semi-MDPs: A Framework for Temporal Abstraction in Reinforcement Learning},
  author={Richard S. Sutton and Doina Precup and Satinder Singh},
  journal={Artificial Intelligence},
  volume={112},
  number={1--2},
  pages={181--211},
  year={1999},
  DOI={10.1016/S0004-3702(99)00052-1},
  url={https://doi.org/10.1016/S0004-3702(99)00052-1}
}

@inproceedings{vezhnevets2017feudal,
  title={FeUdal Networks for Hierarchical Reinforcement Learning},
  author={Alexander Sasha Vezhnevets and Simon Osindero and Tom Schaul and Nicolas Heess and Max Jaderberg and David Silver and Koray Kavukcuoglu},
  booktitle={Proceedings of the 34th International Conference on Machine Learning},
  series={Proceedings of Machine Learning Research},
  volume={70},
  pages={3540--3549},
  year={2017},
  publisher={PMLR},
  url={https://proceedings.mlr.press/v70/vezhnevets17a.html}
}

@inproceedings{kulkarni2016hierarchical,
  title={Hierarchical Deep Reinforcement Learning: Integrating Temporal Abstraction and Intrinsic Motivation},
  author={Tejas D. Kulkarni and Karthik R. Narasimhan and Ardavan Saeedi and Joshua B. Tenenbaum},
  booktitle={Advances in Neural Information Processing Systems},
  volume={29},
  year={2016},
  eprint={1604.06057},
  archivePrefix={arXiv},
  url={https://arxiv.org/abs/1604.06057}
}

@inproceedings{jaderberg2017reinforcement,
  title={Reinforcement Learning with Unsupervised Auxiliary Tasks},
  author={Max Jaderberg and Volodymyr Mnih and Wojciech Marian Czarnecki and Tom Schaul and Joel Z. Leibo and David Silver and Koray Kavukcuoglu},
  booktitle={International Conference on Learning Representations},
  year={2017},
  eprint={1611.05397},
  archivePrefix={arXiv},
  url={https://arxiv.org/abs/1611.05397}
}

@article{binmore1986nash,
  title={The Nash Bargaining Solution in Economic Modelling},
  author={Ken Binmore and Ariel Rubinstein and Asher Wolinsky},
  journal={The RAND Journal of Economics},
  volume={17},
  number={2},
  pages={176--188},
  year={1986},
  DOI={10.2307/2555382},
  url={https://doi.org/10.2307/2555382}
}

@book{osborne1990bargaining,
  title={Bargaining and Markets},
  author={Martin J. Osborne and Ariel Rubinstein},
  publisher={Academic Press},
  address={San Diego, CA},
  year={1990},
  ISBN={9780125286329}
}

@misc{schulman2017proximal,
  title={Proximal Policy Optimization Algorithms},
  author={John Schulman and Filip Wolski and Prafulla Dhariwal and Alec Radford and Oleg Klimov},
  year={2017},
  eprint={1707.06347},
  archivePrefix={arXiv},
  primaryClass={cs.LG},
  url={https://arxiv.org/abs/1707.06347}
}

@article{vinyals2019grandmaster,
  title={Grandmaster Level in StarCraft II Using Multi-Agent Reinforcement Learning},
  author={Oriol Vinyals and Igor Babuschkin and Wojciech M. Czarnecki and Micha{\"e}l Mathieu and Andrew Dudzik and Junyoung Chung and David H. Choi and Richard Powell and Timo Ewalds and Petko Georgiev and Junhyuk Oh and Dan Horgan and Manuel Kroiss and Ivo Danihelka and Aja Huang and Laurent Sifre and Trevor Cai and John P. Agapiou and Max Jaderberg and Alexander S. Vezhnevets and R{\'e}mi Leblond and Tobias Pohlen and Valentin Dalibard and David Budden and Yury Sulsky and James Molloy and Tom L. Paine and Caglar Gulcehre and Ziyu Wang and Tobias Pfaff and Yuhuai Wu and Roman Ring and Dani Yogatama and Dario W{\"u}nsch and Katrina McKinney and Oliver Smith and Tom Schaul and Timothy Lillicrap and Koray Kavukcuoglu and Demis Hassabis and Chris Apps and David Silver},
  journal={Nature},
  volume={575},
  number={7782},
  pages={350--354},
  year={2019},
  DOI={10.1038/s41586-019-1724-z},
  url={https://doi.org/10.1038/s41586-019-1724-z}
}

@inproceedings{schulman2016high,
  title={High-Dimensional Continuous Control Using Generalized Advantage Estimation},
  author={John Schulman and Philipp Moritz and Sergey Levine and Michael I. Jordan and Pieter Abbeel},
  booktitle={International Conference on Learning Representations},
  year={2016},
  eprint={1506.02438},
  archivePrefix={arXiv},
  primaryClass={cs.LG},
  url={https://arxiv.org/abs/1506.02438}
}

@inproceedings{he2018decoupling,
  title={Decoupling Strategy and Generation in Negotiation Dialogues},
  author={He He and Derek Chen and Anusha Balakrishnan and Percy Liang},
  booktitle={Proceedings of the 2018 Conference on Empirical Methods in Natural Language Processing},
  pages={2333--2343},
  year={2018},
  publisher={Association for Computational Linguistics},
  address={Brussels, Belgium},
  DOI={10.18653/v1/D18-1256},
  url={https://aclanthology.org/D18-1256/}
}

@inproceedings{ng1999policy,
  title={Policy Invariance under Reward Transformations: Theory and Application to Reward Shaping},
  author={Andrew Y. Ng and Daishi Harada and Stuart Russell},
  booktitle={Proceedings of the Sixteenth International Conference on Machine Learning},
  pages={278--287},
  year={1999},
  publisher={Morgan Kaufmann}
}

@inproceedings{arjona2019rudder,
  title={{RUDDER}: Return Decomposition for Delayed Rewards},
  author={Jose A. Arjona-Medina and Michael Gillhofer and Michael Widrich and Thomas Unterthiner and Johannes Brandstetter and Sepp Hochreiter},
  booktitle={Advances in Neural Information Processing Systems},
  volume={32},
  year={2019},
  eprint={1806.07857},
  archivePrefix={arXiv},
  url={https://arxiv.org/abs/1806.07857}
}

@article{kramar2022negotiation,
  title={Negotiation and honesty in artificial intelligence methods for the board game of Diplomacy},
  author={Kram{\'a}r, J{\'a}nos and Eccles, Tom and Gemp, Ian and Tacchetti, Andrea and McKee, Kevin R. and Malinowski, Mateusz and Graepel, Thore and Bachrach, Yoram},
  journal={Nature Communications},
  volume={13},
  pages={7214},
  year={2022},
  doi={10.1038/s41467-022-34473-5}
}
% \IfFileExists{overleaf-ieee/references.bib}
%   {\bibliography{overleaf-ieee/references}}
%   {\IfFileExists{paper/overleaf-ieee/references.bib}
%     {\bibliography{paper/overleaf-ieee/references}}
%     {\bibliography{references}}}

%%%%%%%%%%%%%%%%%%%%%%%%%%%%%%%%%%%%%%%%%%%%%%%%%%%%%%%%%%%%%%%%%%%%%%
\newpage
\appendix
\section{Appendix}

%%%%%%%%%%%%%%%%%%%%%%%%%%%%%%%%%%%%%%%%%%%%%%%%%%%%%%%%%%%%%%%%%%%%%%
\subsection*{Reproducibility statement}
The accompanying exports contain the two league runs' 8,640 tournament episode records and 144 matchup counts, their 900 reward-scale summaries (bounded at update 450), the per-episode and per-seat records of the 5,120 policy-swap games, the 512 mixed-bargainer games, and the 4,096 scripted-placement games, and the six-point ablation evaluation records. The historical diagnostic is separately traceable to the original repository's log file. Source hashes and plotting code document provenance, and seed manifests specify shared evaluation randomization. Original training manifests record modified working trees, so exact retraining additionally requires the corresponding runtime patches.

%%%%%%%%%%%%%%%%%%%%%%%%%%%%%%%%%%%%%%%%%%%%%%%%%%%%%%%%%%%%%%%%%%%%%%
\subsection{Additional Architecture Details}\label{apndx:arch}
\noindent Agents are trained with Actor-Critic style PPO~\cite{schulman2017proximal}, using generalized advantage estimation~\cite{schulman2016high}. The macro policy $\pi_{M,i}(\cdot)$, macro critic $V_{M,i}^{\pi}(\cdot)$, and allocation-sensitive auxiliary state value function used in the value bridge $C_{\alpha,i:\theta_{\alpha}}(\cdot)$ are modeled as neural networks with disjoint parameter sets; the bargainer policy $\pi_{B,i}(\cdot)$ and critic share an encoder backbone. 

The full macro state observation in our Catan experiments combines a 453-dimensional board representation, four 18-dimensional player summaries, an 11-dimensional context vector, Bayesian belief-state probabilities for private card ownership, and recent-trade history. Separate policy and macro critic encoders combine modality-specific networks and a trade-history GRU into 512-dimensional representations. %Their parameters are disjoint. %The primary critic, named \texttt{v\_win} in the code, predicts discounted game reward rather than a calibrated probability of winning.

The allocation-sensitive auxiliary state value function used in the value bridge uses a separate, layer-normalized network with a 31-dimensional input. This input includes 13 ego/context dimensions and six dimensions for each opponent agent. The ego features describe asset holdings, private card count, public victory points, construction, and turn progress; each opponent contributes five resource counts and their public victory points. This representation concentrates the critic's input on quantities relevant to resource exchange, while omitting board geometry. %$31\!\rightarrow\!128\!\rightarrow\!128\!\rightarrow\!1$

The bargaining policy combines participant and context MLPs, four-head attention over opponents and pending offers, and a GRU over eight recent offers. A 256-dimensional fused representation feeds a scalar bargaining critic and 13 categorical action heads: a decision head, a target head, ten resource-amount heads, and a pending-offer index head. Sequential feasibility masks condition the sampled components on earlier choices. %PPO reconstructs the same conditional masks when scoring recorded actions.

%%%%%%%%%%%%%%%%%%%%%%%%%%%%%%%%%%%%%%%%%%%%%%%%%%%%%%%%%%%%%%%%%%%%%%
\subsection{Auxiliary Return and Regression Loss}\label{apndx:aux-loss}
The return associated with the rewards provided to the auxiliary state value function used in the value bridge is
\begin{align*}
G_{\alpha,i,t}=\sum_{\ell=0}^{T-t-1}
\gamma_M^\ell r_{M,i}^{(\alpha)}(s_{t+\ell},a_{t+\ell},s_{t+\ell+1}).
%\label{eq:auxiliary-return}
\end{align*}

%\subsubsection{Auxiliary return target and regression loss} 
We model the auxiliary state value as a differentiable function with parameters $\theta_\alpha$, and indicate this dependence by writing $C_{\alpha,i;\theta_\alpha}(\psi_i(s_t))$. Its loss on a minibatch of transitions $\mathcal D$ is
\begin{align*}
\begin{aligned}
\mathcal L_{\alpha}(\theta_\alpha)
&=\frac{1}{2|\mathcal D|}\sum_{(i,t)\in\mathcal D}\left[C_{\alpha,i;\theta_\alpha}(\psi_i(s_t))
-G_{\alpha,i,t}\right]^2.
\end{aligned}
%\label{eq:auxiliary-loss}
\end{align*}

%Writing the auxiliary network parameters explicitly as $\theta_\alpha$, define $c_{i,t}(\theta_\alpha)=C_{\alpha,i;\theta_\alpha}(\psi_i(s_t))$. Its data-fitting loss on a minibatch $\mathcal D$ is
% \begin{equation}
% \begin{aligned}
% \mathcal L_{\alpha}(\theta_\alpha)
% &=\frac{0.5}{|\mathcal D|}\sum_{(i,t)\in\mathcal D}\\
% &\quad\left[c_{i,t}(\theta_\alpha)
% -\operatorname{stopgrad}(\widehat G_{\alpha,i,t})\right]^2.
% \end{aligned}
% \label{eq:auxiliary-loss}
% \end{equation}
% The targets are fixed during the optimizer update. The auxiliary critic has its own parameters and AdamW optimizer, with learning rate $10^{-3}$. The factor $0.5$ is the configured value-loss coefficient, not an additional reward component. The macro actor uses advantages from the primary game critic, not $\widehat A_{\alpha,i,t}$.

\noindent In practice, we construct bootstrapped targets with generalized advantage estimation~\cite{schulman2016high}. 

% Let $c_{i,t}^{\mathrm{old}}$ denote the resource critic's stored prediction at the $t$th macro sample, evaluated before the optimization update. The auxiliary-channel recursion is
% \begin{align}
% \delta_{\alpha,i,t}
% &=r_{\alpha,i,t}+\gamma_M(1-d_t)c_{i,t+1}^{\mathrm{old}}
%                   -c_{i,t}^{\mathrm{old}},\\
% \widehat A_{\alpha,i,t}
% &=\delta_{\alpha,i,t}
%  +\gamma_M\lambda_M(1-d_t)\widehat A_{\alpha,i,t+1},\\
% \widehat G_{\alpha,i,t}
% &=c_{i,t}^{\mathrm{old}}+\widehat A_{\alpha,i,t},
% \label{eq:auxiliary-gae}
% \end{align}
% with $\lambda_M=0.97$. The backward recursion starts with zero residual advantage beyond the rollout; a nonterminal endpoint supplies a bootstrap prediction, while a stored episode boundary masks it. Primary-critic targets are constructed separately using the game-reward channel.

% \paragraph{Separation from bargaining rewards}
% Neither the normalized/clipped critic difference nor the $0.005$ bargaining-completion bonus is included in $r_{\alpha,i,t}$. Those quantities train the bargaining policy and its critic on their own decision clock. In particular, the resource critic is not trained to reproduce its own trade-value differences. It learns from game rewards and the fixed shaping increment; its detached predictions then provide bargaining feedback. Keeping the shaping definition fixed maintains a consistent auxiliary reward specification while leaving critic estimates, opponents, and bargaining-reward normalization free to evolve during learning.

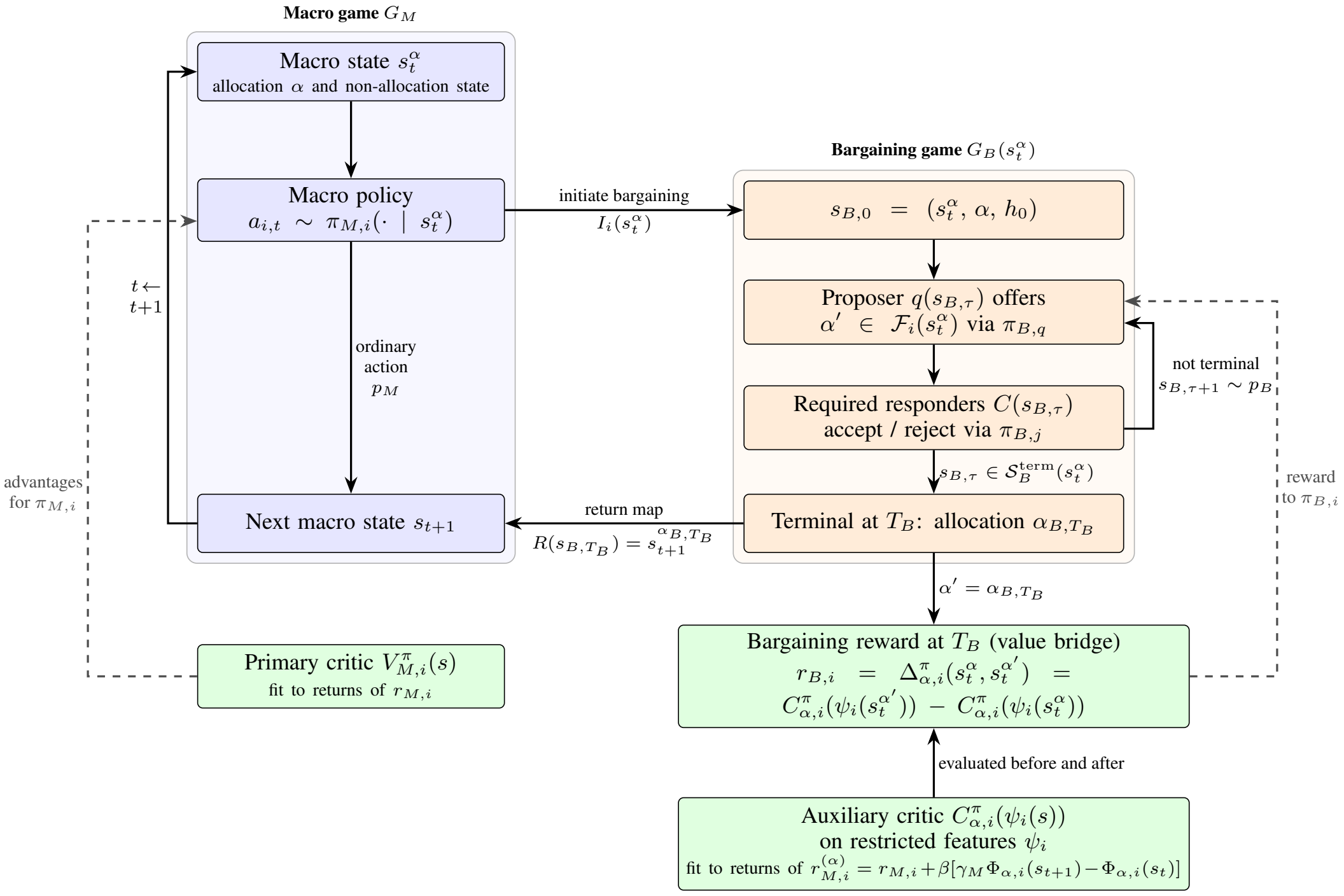
\begin{figure}[!htb]
\centering
\fittext{%
\begin{tikzpicture}[
    >=Stealth,
    font=\small,
    box/.style={draw,rounded corners=2pt,align=center,inner sep=3pt,minimum height=8mm,text width=#1},
    macro/.style={box=#1,fill=blue!10},
    barg/.style={box=#1,fill=orange!15},
    crit/.style={box=#1,fill=green!12},
    flow/.style={->,thick},
    train/.style={->,thick,dashed,gray!60!black},
    lab/.style={font=\scriptsize,align=center,inner sep=1.5pt},
    panel/.style={draw=gray!60,rounded corners=4pt,inner sep=4pt,fill=#1},
]
%%% Macro game G_M (left column)
\node[macro=40mm] (state) at (0,0) {Macro state $s_t^{\alpha}$\\[-1pt]{\scriptsize allocation $\alpha$ and non-allocation state}};
\node[macro=40mm] (pim) at (0,-1.9) {Macro policy\\ $a_{i,t}\sim\pi_{M,i}(\cdot\mid s_t^{\alpha})$};
\node[macro=40mm] (next) at (0,-6.2) {Next macro state $s_{t+1}$};
\draw[flow] (state) -- (pim);
\draw[flow] (pim) -- node[lab,right]{ordinary\\ action\\ $p_M$} (next);
\draw[flow] (next.west) -- ++(-4mm,0) |- node[lab,pos=0.25,left]{$t\!\leftarrow$\\$t{+}1$} (state.west);

%%% Bargaining game G_B(s_t^alpha) (right column)
\node[barg=50mm] (init) at (8.0,-1.9) {$s_{B,0}=(s_t^{\alpha},\,\alpha,\,h_0)$};
\node[barg=50mm] (prop) at (8.0,-3.3) {Proposer $q(s_{B,\tau})$ offers\\ $\alpha'\in\mathcal F_i(s_t^{\alpha})$ via $\pi_{B,q}$};
\node[barg=50mm] (resp) at (8.0,-4.75) {Required responders $C(s_{B,\tau})$\\ accept / reject via $\pi_{B,j}$};
\node[barg=50mm] (term) at (8.0,-6.2) {Terminal at $T_B$: allocation $\alpha_{B,T_B}$};
\draw[flow] (init) -- (prop);
\draw[flow] (prop) -- (resp);
\draw[flow] (resp) -- node[lab,right]{$s_{B,\tau}\in\mathcal S_B^{\mathrm{term}}(s_t^{\alpha})$} (term);
\draw[flow] ([yshift=-1.5mm]resp.east) -- ++(4mm,0) |- node[lab,pos=0.25,right]{not terminal\\ $s_{B,\tau+1}\sim p_B$} ([yshift=-1.5mm]prop.east);

%%% Linking maps
\draw[flow] (pim) -- node[lab,above]{initiate bargaining}
                     node[lab,below]{$I_i(s_t^{\alpha})$} (init);
\draw[flow] (term) -- node[lab,above]{return map}
                      node[lab,below]{$R(s_{B,T_B})=s_{t+1}^{\alpha_{B,T_B}}$} (next);

%%% Critics and value bridge (bottom row)
\node[crit=40mm] (vm) at (0,-8.3) {Primary critic $V_{M,i}^{\pi}(s)$\\ {\scriptsize fit to returns of $r_{M,i}$}};
\node[crit=68mm] (delta) at (8.0,-8.3) {Bargaining reward at $T_B$ (value bridge)\\ $r_{B,i}=\Delta_{\alpha,i}^{\pi}(s_t^{\alpha},s_t^{\alpha'})
   = C_{\alpha,i}^{\pi}(\psi_i(s_t^{\alpha'}))-C_{\alpha,i}^{\pi}(\psi_i(s_t^{\alpha}))$};
\node[crit=68mm] (caux) at (8.0,-10.6) {Auxiliary critic $C_{\alpha,i}^{\pi}(\psi_i(s))$ on restricted features $\psi_i$\\ {\scriptsize fit to returns of $r_{M,i}^{(\alpha)}=r_{M,i}+\beta[\gamma_M\Phi_{\alpha,i}(s_{t+1})-\Phi_{\alpha,i}(s_t)]$}};
\draw[flow] (term) -- node[lab,right]{$\alpha'=\alpha_{B,T_B}$} (delta);
\draw[flow] (caux) -- node[lab,right]{evaluated before and after} (delta);
\draw[train] (vm.west) -- ++(-15mm,0) |- node[lab,pos=0.2,left]{advantages\\ for $\pi_{M,i}$} ([yshift=-1.5mm]pim.west);
\coordinate (rl) at ([xshift=21mm]prop.east);
\draw[train] (delta.east) -- (delta.east -| rl)
   -- node[lab,right]{reward\\ to $\pi_{B,i}$} ([yshift=1.5mm]prop.east -| rl)
   -- ([yshift=1.5mm]prop.east);

%%% Panels
\begin{scope}[on background layer]
\node[panel=blue!3,fit=(state)(pim)(next),label={[font=\scriptsize\bfseries]above:Macro game $G_M$}] {};
\node[panel=orange!4,fit=(init)(prop)(resp)(term),label={[font=\scriptsize\bfseries]above:Bargaining game $G_B(s_t^{\alpha})$}] {};
\end{scope}
\end{tikzpicture}}
\caption{Linked macro and bargaining games with the allocation-sensitive value bridge. The macro policy either takes an ordinary action, with transitions governed by $p_M$, or initiates bargaining through the initiation map $I_i$. In the bargaining game, the active proposer offers a feasible reallocation, the required counterparties accept or reject, and play continues under $p_B$ until a terminal state at $T_B$; the return map $R$ resumes the macro game at $s_{t+1}^{\alpha_{B,T_B}}$. The primary critic $V_{M,i}^{\pi}$ is fit to macro-game returns and supplies the macro policy's advantages. The auxiliary critic $C_{\alpha,i}^{\pi}$ is fit to the shaped return on the restricted features $\psi_i(s)$, and its difference between the allocations before and after bargaining is the bargainers' terminal reward $r_{B,i}$. Solid arrows are state flow; dashed arrows are learning signals.}
\label{fig:architecture}
\end{figure}

%%%%%%%%%%%%%%%%%%%%%%%%%%%%%%%%%%%%%%%%%%%%%%%%%%%%%%%%%%%%%%%%%%%%%%
\subsection{Hyperparameters}\label{apndx:hypp}
\begin{table}[t]
\caption{Optimization settings, identical for the league runs and the six-point ablation runs.}
\label{tab:hparams}
\centering
\footnotesize
\setlength{\tabcolsep}{3pt}
\begin{tabular}{@{}lcc@{}}
\toprule
Setting & Macro & Bargainer\\
\midrule
Discount & 0.995 & 0.99\\
GAE parameter & 0.97 & 0.95\\
PPO clip range & 0.2 & 0.2\\
Epochs per update & 3 & 2 maximum\\
Minibatch size & 512 & 512\\
Entropy coefficient & 0.10 & 0.04\\
Value-loss coefficient & 0.5 & 0.5\\
Actor learning rate & $10^{-4}$ & $3\times10^{-6}$\\
Primary-critic learning rate & $10^{-4}$ & Shared optimizer\\
Resource-critic learning rate & $10^{-3}$ & ---\\
Gradient-norm clip & 1.0 per branch & 0.5\\
Approximate KL stopping threshold & --- & 0.3\\
AdamW weight decay & $10^{-4}$ & $10^{-4}$\\
AdamW numerical epsilon & $10^{-5}$ & $10^{-5}$\\
Mixed precision & FP16 & FP16\\
\bottomrule
\end{tabular}
\end{table}

%%%%%%%%%%%%%%%%%%%%%%%%%%%%%%%%%%%%%%%%%%%%%%%%%%%%%%%%%%%%%%%%%%%%%%
\subsection{Reward Implementation}\label{apndx:rewards}
The game-reward component is based on victory-point progress. At a reward check, let $v_i^-$ be the player's previously recorded total victory points, $v_i^+$ its current total, and $W=10$ the winning threshold. The point-based contribution is
\begin{equation}
r_{M,i}^{\mathrm{check}}=
\begin{cases}
10,&v_i^-<W\leq v_i^+,\\
\min(v_i^+,W)-\min(v_i^-,W),&\text{otherwise}.
\end{cases}
\label{eq:point-reward}
\end{equation}
Thus the threshold-crossing reward replaces, rather than supplements, the ordinary point increment. Transitions without a point-reward check contribute no additional point reward. The evaluated configuration has no negotiation-attempt cost or failed-negotiation penalty.

The shaping potential measures partial fulfillment of construction costs. Let $\mathcal B$ contain roads, settlements, cities, and development cards, let $c_{bk}$ be the cost of resource $k$ for build type $b$, and set $R_b=\{k:c_{bk}>0\}$. For holdings $\alpha_i$, define
\begin{equation}
\Phi_i(\alpha_i)=
\frac{1}{|\mathcal B|}\sum_{b\in\mathcal B}
\frac{1}{|R_b|}\sum_{k\in R_b}
\sqrt{\min\!\left(\frac{\alpha_{i,k}}{c_{bk}},1\right)}.
\label{eq:construction-potential}
\end{equation}
In resource order (wood, brick, wheat, sheep, ore), the cost vectors are
\begin{align*}
c_{\mathrm{road}}&=(1,1,0,0,0),\\
c_{\mathrm{settlement}}&=(1,1,1,1,0),\\
c_{\mathrm{city}}&=(0,0,2,0,3),\\
c_{\mathrm{development}}&=(0,0,1,1,1).
\end{align*}
The potential lies in $[0,1]$ and measures resource readiness, not whether a legal building location or piece is available. Its definition and weight are held fixed throughout training. It encodes construction requirements without specifying player-exchange prices, proposal targets, or acceptance thresholds.

The raw bridge difference is normalized by an exponentially weighted RMS estimate (decay 0.99) to a target of 0.05 and clipped to $[-0.15,0.15]$; an executed exchange adds a completion bonus of 0.005, one tenth of that target, and an unsuccessful session receives zero. All arms, including the full-state arm, use the same normalizer. A six-point arm trained without the bonus wins 26.6\% against 25.4\% for the full recipe at update 50, so the bonus does not drive the behavior.

%%%%%%%%%%%%%%%%%%%%%%%%%%%%%%%%%%%%%%%%%%%%%%%%%%%%%%%%%%%%%%%%%%%%%%
\subsection{Data Collection}\label{apndx:collection}
Collection uses 20 NVIDIA T4 ranks with 18 environments per rank and a 512-transition macro horizon. Each nominal update therefore collects 184,320 learner macro transitions. Rank zero optimizes the gathered trajectories and broadcasts parameters. A complete bargaining invocation occupies one stored macro transition, independently of its number of internal bargaining events; bargainer returns use their own decision clock. These transition counts exclude opponent actions and internal bargaining decisions.

%%%%%%%%%%%%%%%%%%%%%%%%%%%%%%%%%%%%%%%%%%%%%%%%%%%%%%%%%%%%%%%%%%%%%%
\subsection{Training League}\label{apndx:league}
\noindent The league maintains separate macro and bargaining snapshot pools. Opponent macro and bargainer policies are sampled separately, so an opponent's two policies need not come from the same update during training. Once the pools are populated, each policy slot has a 0.1 probability of using the current policy; otherwise it draws a frozen opponent using a variance-weighted version of prioritized fictitious self-play. %Only the designated learning agent contributes trajectories to be used for training updates. 

\paragraph{Base snapshot-pool recipe}
The base recipe adds snapshots every ten updates and retains up to 20 recent snapshots, alongside at most 60 historical anchors saved every 100 updates. An ordinary pool draw selects the anchor branch with probability 0.2 and samples uniformly within that branch. Recent snapshots use the legacy difficulty-weighted sampler, whose raw weight is proportional to $\exp(-m_j)$, where $m_j$ is an exponentially weighted learner-outcome score. The base recipe therefore already uses prioritized opponents; the six-point control and ablation runs of Section~\ref{sec:ablation} use it unchanged.

\paragraph{Variance-weighted PFSP}
The league extension uses prioritized fictitious self-play, following the population-training motivation of AlphaStar~\cite{vinyals2019grandmaster}. For a snapshot tag $j$, an outcome report $z\in\{-1,0,1\}$ denotes a learner loss, draw, or win. The rank-local score and raw sampling weight are
\begin{align}
m_j &\leftarrow 0.95m_j+0.05z,\qquad m_j^{(0)}=0,\nonumber\\
\widehat p_j&=\operatorname{clip}\!\left(\frac{m_j+1}{2},0,1\right),
&w_j&=\widehat p_j(1-\widehat p_j).
\label{eq:pfsp-weight}
\end{align}
Here $\widehat p_j$ is a draw-adjusted learner-outcome estimate, not a pairwise win probability against $j$ alone: the same four-player game outcome is reported for each pool-controlled opponent slot. Completed training games update these scores on the collecting rank; scores are not globally averaged across ranks. Routine pool-based evaluation also reports outcomes to its local pool.

Within the recent-plus-exploiter candidate set $\mathcal P$, the implemented distribution is
\begin{align}
\widetilde q_j&=\max\!\left(\frac{w_j}{\sum_{k\in\mathcal P}w_k},0.05\right),
&q_j&=\frac{\widetilde q_j}{\sum_{k\in\mathcal P}\widetilde q_k}.
\label{eq:pfsp-probability}
\end{align}
All-zero weights fall back to uniform sampling. The 0.05 floor is applied \emph{before} the final renormalization, so it is not a guaranteed minimum final probability. This weighting emphasizes intermediate observed outcomes rather than exclusively sampling the hardest opponents.

\paragraph{Anchors, reference draws, and admission}
League anchors are saved every 50 updates, with a capacity of 60. Conditional on reaching the ordinary pool sampler, the anchor branch has probability 0.4 and samples uniformly; the other branch uses Eq.~\eqref{eq:pfsp-probability} over up to 20 recent snapshots and six exploiter snapshots. The macro pool also performs two sequential reference-draw tests before this branch choice: probability 0.05 for a uniform-legal random macro policy, then, if that test fails, probability 0.05 for the oldest available anchor. The bargaining pool does not perform these two tests. These are training opponents, not an unseen test set, despite the configuration's ``holdout'' naming. Fallbacks handle initially empty pools and unavailable anchors.

Regular snapshots are considered every ten updates. A candidate is admitted if it wins at least 25\% of 36 stochastic games against three copies of the most recently admitted regular checkpoint hierarchy. The first snapshot and every anchor tick bypass this gate. Admission accepts or rejects the macro and bargaining snapshots together; rejection does not roll back the live learner. This gate is a pool-management heuristic, not a statistical guarantee of improvement. Its games are distinct from the reported checkpoint tournaments.

\paragraph{Exploiter opponents}
Each league run has a separate exploiter learner: seed 184674 targets main seed 221099, and seed 993645 targets main seed 408751. Exploiters train against frozen copies of their target main hierarchy, checking for a newer target checkpoint every ten exploiter updates. Every 25 exploiter updates they donate macro and bargaining snapshots to the target pools; donation logs confirm this mechanism operated. The main pools periodically rescan for these external snapshots and retain at most six exploiter tags per pool. These two auxiliary learners are not counted as additional independently evaluated main-agent league runs. Their training interactions and donation/admission evaluations are not included in the tournament game totals below.

%%%%%%%%%%%%%%%%%%%%%%%%%%%%%%%%%%%%%%%%%%%%%%%%%%%%%%%%%%%%%%%%%%%%%%
\subsection{Experimental Design}
\label{sec:eval-design}
\noindent We evaluate learned policies in fixed tournaments with no parameter updates. Whenever two policies or experimental conditions are compared, we use common random numbers so that corresponding games share board generation, player order, dice rolls, and other exogenous events. We report paired bootstrap confidence intervals over games. Full tournament schedules, random seeds, bootstrap procedures, and treatment of draws are provided in Appendix \ref{apndx:exp}.

\paragraph{Checkpoint tournaments}
For each league run, we evaluate the complete macro--bargaining hierarchy every 50 training updates from update 50 through update 450. Each checkpoint matchup contains 60 games, and both components of every opponent are drawn from the same checkpoint. To measure within-league run progress, we compare the update-50 and update-450 agents against the same set of intermediate opponents, yielding 420 paired games per candidate. These comparisons measure progress against a common opponent population rather than uncertainty across additional training seeds.

\paragraph{Paired policy and placement experiments}
The policy-swap, mixed-bargainer, and scripted-placement experiments compare policies against three fixed opponents over 256 paired games per condition. Common randomization holds the exogenous random inputs fixed across conditions and balances the evaluated agent across the four starting positions. These experiments isolate the effects of changing the macro policy, bargaining policy, or initial-placement policy while leaving the evaluation environment and opponents unchanged.

\paragraph{Value-bridge ablation}
We conduct a separate six-victory-point experiment comparing three bargaining reward designs: the proposed allocation-sensitive value bridge, the primary macro critic's pre/post-bargaining value difference, and no learned value difference beyond a completion bonus. Three independently trained value-bridge runs serve as controls, while each ablation contains one fresh training seed. Policies are evaluated in paired 256-game comparisons against fixed control opponents; random-bargainer and independently trained bridge policies provide additional reference conditions. Because the ablation alternatives contain only one training seed each, these comparisons characterize the resulting trained policies but do not estimate variability across training runs.

%%%%%%%%%%%%%%%%%%%%%%%%%%%%%%%%%%%%%%%%%%%%%%%%%%%%%%%%%%%%%%%%%%%%%%
\subsection{Evaluation and Statistical Procedures}\label{apndx:exp}
\paragraph{Common Randomization and Uncertainty Estimates} All policy evaluations are conducted in fixed tournaments with learning disabled. Within each paired comparison, games use common random numbers: the evaluation root seed and episode index jointly determine separate random streams for board generation, player order, dice rolls, development cards, and other stochastic events. Corresponding episodes therefore share the same exogenous realization across experimental conditions, although their endogenous trajectories may diverge as the evaluated policies take different actions.

Unless otherwise noted, draws are coded as non-wins when calculating win rates. Confidence intervals are computed by resampling paired episode indices rather than treating observations from different conditions as independent. The reported intervals are pointwise, are not adjusted for multiple comparisons, and are conditional on the trained policies and selected opponent populations. They quantify evaluation uncertainty arising from stochastic gameplay but not variability across additional training seeds.

\paragraph{Checkpoint Tournaments}
We evaluate each league run at updates $50,100,\ldots,450$. Both the macro and bargaining policies of an evaluated agent are taken from the same checkpoint. Opponents are likewise evaluated as complete checkpoint hierarchies: their macro and bargaining policies are not independently crossed during these tournaments.

Each populated checkpoint matchup contains 60 games. For each league run, the resulting tournament matrix contains 72 populated matchups and therefore 4,320 games. Across the two league runs, the checkpoint tournaments contain 8,640 games, of which 8,625 produce a winner and 15 end in draws. All checkpoint tournaments use evaluation root seed (777001).

To compare the update-50 and update-450 agents within a league run, we restrict both candidates to the common opponent checkpoints from updates 100 through 400. The seven common opponents yield $7\times 60=420$ games for each candidate. Because the two candidates face the same opponent checkpoint under the same 60 episode indices, the comparison is paired by both opponent and exogenous game realization.

We construct 95\% confidence intervals for the early-to-late win-rate difference using 20,000 paired cluster-bootstrap replicates with analysis seed (20260907). Each replicate resamples the 60 episode indices and applies the same sampled indices jointly across the seven common opponents. Clustering by episode index preserves the common-random-number dependence across opponent matchups.

\paragraph{Policy-Swap, Mixed-Bargainer, and Placement Experiments} The policy-swap, mixed-bargainer, and scripted-placement experiments use a common paired design. In each experiment, the evaluated agent faces three fixed opponents. Every experimental cell contains 256 games generated from evaluation root seed (424242). The evaluated agent occupies each of the four starting positions in exactly 64 games.

For a given episode index, all experimental cells receive the same board, player order, dice sequence, development-card deck, and other exogenous random variables. Comparisons between cells therefore estimate within-episode effects of changing the macro policy, bargaining policy, or placement policy. We construct 95\% confidence intervals from 10,000 paired bootstrap replicates over the 256 episode indices. Draws are coded as non-wins; five of the 5,120 policy-swap games end in draws.

\paragraph{Six-Point Value-Bridge Ablation} The value-bridge ablation uses a six-victory-point version of the environment to reduce the computational cost of training multiple conditions. The experiment compares three bargaining reward designs:
\begin{enumerate}
\item \textbf{Allocation-sensitive bridge.} The bargaining policy receives the normalized and clipped pre/post-bargaining difference from the allocation-sensitive auxiliary critic.

\item \textbf{Full-state difference.} The allocation-sensitive bridge is replaced by the corresponding pre/post-bargaining difference from the primary full-state macro critic.

\item \textbf{No learned bridge.} The learned value-difference reward is removed, leaving only the bargaining-completion bonus.

\end{enumerate}
Three completed allocation-sensitive-bridge runs, with training seeds (957223), (534875), and (169504), serve as controls. The full-state-difference and no-bridge conditions each contain one independently trained run, with seeds (156449) and (509782), respectively. Except for the bargaining reward source, the ablation runs use the same six-point environment, architecture, optimization settings, and training procedure as the corresponding controls.

At each evaluated training update, an ablation policy plays 256 paired games against three copies of the allocation-sensitive control trained with seed (957223). Evaluations use root seed (515151). We additionally evaluate each trained macro policy with a random bargaining policy to measure dependence on its learned bargainer. The independently trained allocation-sensitive control with seed (534875) provides a second bridge-trained reference, allowing the observed differences between ablation arms and the primary control to be compared with variation between two bridge-trained policies.

All ablation comparisons use paired episode indices and common exogenous randomization. Because the two ablation conditions contain only one training seed each, their evaluation intervals measure stochastic game-level uncertainty conditional on the trained policies. They do not estimate the distribution of outcomes that would result from retraining each condition with new random seeds and should not be interpreted as across-seed significance tests.

%%%%%%%%%%%%%%%%%%%%%%%%%%%%%%%%%%%%%%%%%%%%%%%%%%%%%%%%%%%%%%%%%%%%%%
\subsection{Additional Results}\label{apndx:results}
\begin{table}[t]\centering\footnotesize
\caption{Bridge signal against the potential and against fixed prices over the executed trades of the update-400 swap games. ``Fixed prices'' is the best linear fit of the bridge signal on the five per-resource hand changes, i.e.\ the best possible fixed price list.}

\label{tab:VB_vs_PBRS}
\begin{tabular}{p{0.56\textwidth}p{0.36\textwidth}}
\toprule
Quantity & Value \\
\midrule
%Pearson $r(\dv,\dphi)$ [95\% bootstrap] & 0.34 \ci{0.33}{0.35} \\
% $R^2$ Value Bridge w/ PBRS vs PBRS & 0.22 \\
$R^2$ Value Bridge vs PBRS & 0.12 \\
%Sign agreement where both are non-zero & 71\% \\
$R^2$ Value Bridge vs best fixed per-resource price list & 0.07 \\%(all fitted prices $|b|<0.025$) \\
%$R^2$ of prices $+\ \dphi$ together & 0.18 \\
$R^2$ Value Bridge vs bank trades (price fixed by rule) & 0.02 \\%$r$, $R^2$ & 0.14, 0.02 \\
Own trades where the opponents' holdings contribute a non-zero term & 47\% \\
% Third parties ($\dphi=0$ by construction): median $|\dv|$ vs traders' & 0.042 vs 0.134 (31\% above half a trader's median) \\
% Same exchange (3 wheat $\to$ 1 ore, $n=516$): 10th--90th percentile of $\dv$ & $-0.06$ to $+0.29$; negative 17\% of the time \\
% Per-cell $r$ (L1/L2 $\times$ Panel A/B) & 0.31 -- 0.38 \\
\midrule
% After adding back the shaping term ($\dv + 0.2\,\dphi$, see below): $r$, $R^2$ & 0.47, 0.22 \\
Value Bridge and Potential disagree on sign & 29\%\\%(critic $+$/pot.\ $-$; critic $-$/pot.\ $+$) & 29\% (17\%; 10\%) \\
\bottomrule
\end{tabular}
\end{table}

\begin{table}[t]
\caption{Complete hierarchies against common opponents (updates 100--400), both league runs. Rates are percentages; gains and paired 95\% intervals are percentage points; 420 games per candidate.}
\label{tab:performance}
\centering
\footnotesize
\setlength{\tabcolsep}{3pt}
\fitcolumn{%
\begin{tabular}{@{}rcrrl@{}}
\toprule
Seed & Updates & Early & Late & Gain [95\% interval]\\
\midrule
221099 & 50 / 450 & 16.4 & 28.8 & $+12.4\;[5.5,19.5]$\\
408751 & 50 / 450 & 14.5 & 23.6 & $+9.0\;[2.6,15.5]$\\
\bottomrule
\end{tabular}}
\end{table}

\begin{table}[t]
\caption{Policy-swap win rates of the evaluated seat (percent, 256 games per cell). Panel A: own-league run homogeneous 3xU400. Panel B: cross-league run mixed table U150/U300/U400 (other seed).}
\label{tab:swap-winrates}
\centering
\footnotesize
\setlength{\tabcolsep}{3pt}
\fitcolumn{%
\begin{tabular}{@{}llrrrrr@{}}
\toprule
Panel & league run & C1 & C2 & C3 & C4 & C5\\
\midrule
A & 221099 & 15.6 & 24.6 & 11.3 & 23.0 & 2.0\\
A & 408751 & 14.8 & 21.1 & 14.1 & 22.3 & 2.7\\
B & 221099 & 17.2 & 25.8 & 16.4 & 29.3 & 5.9\\
B & 408751 & 18.8 & 28.9 & 13.3 & 28.1 & 2.3\\
\bottomrule
\end{tabular}}
\end{table}

%%%%%%%%%%%%%%%%%%%%%%%%%%%%%%%%%%%%%%%%%%%%%%%%%%%%%%%%%%%%%%%%%%%%%%
\subsection{Initial Placement: The macro policy's Remaining Weakness}
\label{apndx:placement}
\noindent A settlement's expected production is summarized by its \emph{pips}, the number of dice combinations that roll each adjacent number token ($6-|7-n|$ for token $n$; 6 and 8 carry five pips, 2 and 12 one). We score every initial placement in the 5,120 swap games and regenerate each board from its seed to compute two references: a random legal snake draft and a greedy draft that always takes the max-pip legal node.

\paragraph{Learned placement is far from greedy} The two initial settlements total 12.8 pips under the random draft, 15.8 for update-50 macro policies, 16.7 to 16.8 for updates 150 to 400, and 21.1 under the greedy draft. The update-400 macro policy takes the best available node on 9\% of its picks, its chosen node ranks eighth by median among the 40 to 50 legal nodes, and as first mover it picks an 8.4-pip node when a 13.1-pip node is available. The paired update-50 to update-400 improvement is $+0.8$ to $+1.1$ pips in every cell, complete by update 150: the only macro policy improvement the data detect. The macro policy did learn ports: 81\% of players open on a port and 47\% on a 2:1 port, against 56\% for random placement, although port access separates winners only weakly (85\% of winners versus 80\% of non-winners). Placement matters a great deal for the outcome: ranking the four seats within each game by opening pips, the highest seat wins 44\%, the second 27\%, the third 16\%, and the lowest 8\%; even at all-update-400 tables, seats opening with 22 or more pips win 54\% and seats with 12 or fewer win 6\%. Part of this gap is a design choice of ours in the environment interface. The macro observation encodes each tile's number token as a raw integer 0--12, which is non-monotonic in production: the two-dice total has a triangular distribution peaking at 7, so 6 and 8 carry five combinations each and 2 and 12 one. The macro policy therefore has to infer the dice distribution from sparse game reward rather than read production directly, and the evidence is that it did so only partially, whereas ports, which the observation marks explicitly, it learned to seek.

\paragraph{Scripted-placement interventions} To measure what learned placement costs, we replace initial placement with the greedy rule while the update-400 macro policy and bargainer play from the first main turn, in four variants: the evaluated seat only or all four seats, and both setup picks or only the first pick (the second pick then returns to the learned macro policy). Every variant plays the 256 shared boards against Panels A and B and is paired with the C4 games. Table~\ref{tab:placement} reports the effects.

\begin{table}[t]
\caption{Scripted pip-greedy placement versus learned placement, paired win-rate effects of the evaluated update-400 hierarchy in percentage points [95\% paired interval], 256 pairs per cell. Pips are the evaluated seat's two-settlement total.}
\label{tab:placement}
\centering
\footnotesize
\setlength{\tabcolsep}{5pt}
\fittext{%
\begin{tabular}{@{}lcllll@{}}
\toprule
Scripted seats, picks & Pips & 221099 A & 221099 B & 408751 A & 408751 B\\
\midrule
learned (reference C4) & 16.7 & 23.0\% & 29.3\% & 22.3\% & 28.1\%\\
seat 0, both picks & 24.6 & $+26.6\;[19.1,34.0]$ & $+18.0\;[10.5,25.8]$ & $+34.8\;[27.0,42.2]$ & $+26.2\;[18.4,34.0]$\\
seat 0, first pick & 21.0 & $+14.5\;[7.4,21.5]$ & $+8.6\;[1.6,15.6]$ & $+19.1\;[11.7,26.6]$ & $+13.7\;[5.9,21.5]$\\
all four, both picks & 21.0 & $+3.5\;[-3.9,10.9]$ & $-4.7\;[-12.5,3.1]$ & $-2.3\;[-9.8,4.7]$ & $+7.0\;[-1.2,15.2]$\\
all four, first pick & 18.6 & $-0.4\;[-7.4,6.6]$ & $-0.4\;[-8.2,7.4]$ & $-0.8\;[-7.8,6.2]$ & $+3.9\;[-4.3,12.1]$\\
\bottomrule
\end{tabular}}
\end{table}

Scripting both of the evaluated seat's picks raises its win rate from 22--29\% to 47--57\%, a gain of 18 to 35 points, with every scripted pick verified to be the max-pip legal node. Scripting only its opening settlement recovers 9 to 19 points; the learned second pick then reaches 21.0 pips, still 3.6 short of the greedy 24.6. The 24.6 exceeds the 21.1 of an all-greedy draft because the learned opponents leave high-production intersections unclaimed, so the one-seat gains are a ceiling. When all four seats place greedily, every seat opens at 21.0 pips and all effects include zero, as a symmetric intervention should; the same holds for greedy first picks at all seats (18.6 pips). The one-seat first-pick cell is the cleanest statement: replacing only the opening settlement with the max-pip legal node raises the late agent's win rate by 9 to 19 points on identical boards, at the 21-pip level a fair greedy table also reaches. Greedy pips is a production ceiling, not an optimal placement rule. Good openings sometimes give up pips for resource diversity, a 2:1 port, the ore--wheat pairing that cities require, or an expansion route, and the fully greedy table does not beat the learned one. The intervention therefore measures the cost of under-weighting production at the opening, not the distance from the learned macro policy to optimal placement.

%%%%%%%%%%%%%%%%%%%%%%%%%%%%%%%%%%%%%%%%%%%%%%%%%%%%%%%%%%%%%%%%%%%%%%
\subsection{Game Duration}
\label{sec:game-duration}
\noindent We measure duration by the environment's dice-roll counter. Across the two league tournaments, the 8,625 games with a winner required a median of 99 rolls (interquartile range 82--123, mean 112.2); restricted to matchups between updates 400 and 450, 239 games had a median of 89 rolls (76.5--111, mean 97.9). In the swap experiment the update-400 mirror tables (C4 on Panel A) have a median of 92 rolls and means of 102 to 108, and over all 5,115 decided swap games the median is 96 with 10th and 90th percentiles of 66 and 155. Five of 5,120 games reached the step cap.

Duration depends on all four players, so we read it as an absolute measure of a table's efficiency rather than of one agent's strength, and the placement interventions show how much of it is set at the opening. When the evaluated seat places greedily on both picks, its wins take 82 to 88 rolls against 107 to 111 for the learned agent's own wins, which are the slowest games in the data: the learned agent wins by outlasting the table rather than by racing to ten points. When all four seats place greedily, the whole table finishes about 10\% sooner, 90 to 96 rolls on average (medians 82--88) against 102 to 108 (median 92), with wins and losses equally long. The shortest games in the study are these fully greedy tables: the own-league run table of seed 408751 has a median of 82 rolls, against 92 on the same boards under learned placement, and the one-seat greedy cells of that league run have medians of 83; greedy first picks alone barely change pace, so the second settlement is what speeds up the economy. Conversely, tables of early bargainers play 143 to 148 rolls. Bargaining quality and placement quality therefore both act on pace, in opposite directions from the learned agent's current setting. We do not compare these durations with human play, for which we have no matched measurement.

%%%%%%%%%%%%%%%%%%%%%%%%%%%%%%%%%%%%%%%%%%%%%%%%%%%%%%%%%%%%%%%%%%%%%%
\subsection{Scale of Learned Value Feedback Relative to PBRS}
\label{sec:reward-scales}
\noindent We examine the first 450 training updates of each league run, matching the evaluation cutoff. For each update and each signal, RMS magnitude is reconstructed as the square root of the squared logged mean plus the squared population standard deviation, and we divide the RMS of raw session value differences by the RMS of actual weighted immediate PBRS increments, before bargaining-reward normalization and clipping. The median per-update ratios are 5.53 and 5.52 (Table~\ref{tab:reward-scales}); the raw value difference exceeds the PBRS increment in 898 of 900 updates, the exceptions being the first update of each league run, and the last-50-update medians are 5.32 and 5.34. Retaining PBRS therefore does not imply that its immediate increment is larger than the learned feedback. PBRS helps train the very critic producing those differences, so this diagnostic does not establish causal independence from shaping; the ablation of Section~\ref{sec:ablation} addresses causality directly.

\begin{table}[t]
\caption{Magnitude diagnostics over the first 450 training updates of each league run. RMS columns are medians over updates; ratios are medians of per-update ratios. ``Last 50'' denotes the last 50 analyzed updates.}
\label{tab:reward-scales}
\centering
\footnotesize
\setlength{\tabcolsep}{3pt}
\fitcolumn{%
\begin{tabular}{@{}rrrrrr@{}}
\toprule
Seed & Updates & Delta RMS & PBRS RMS & Ratio & Last 50\\
\midrule
221099 & 450 & 0.149 & 0.0268 & 5.53 & 5.32\\
408751 & 450 & 0.148 & 0.0267 & 5.52 & 5.34\\
\bottomrule
\end{tabular}}
\end{table}

%%%%%%%%%%%%%%%%%%%%%%%%%%%%%%%%%%%%%%%%%%%%%%%%%%%%%%%%%%%%%%%%%%%%%%
\subsection{Bargaining failure early in development}
\label{sec:barg-fail}
\begin{figure}[t]
\centering
\includegraphics[width=\columnwidth]{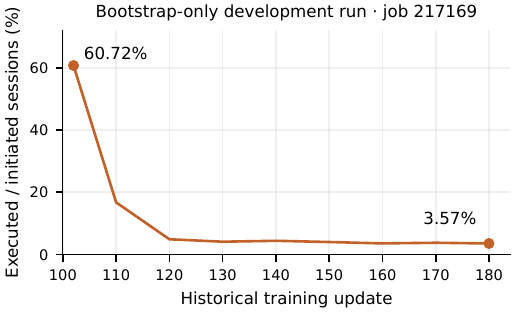}
\caption{Development diagnostic from a single January 2026 job that rewarded the bargainer with a full-state critic difference only: unsmoothed logged training agreement rates collapse to near zero. It is an earlier six-point setting with different training settings and is not part of the matched ablation.}
\label{fig:historical-collapse}
\end{figure}

\noindent Earlier development runs show the same loss of selectivity in the other direction. In the January 2026 repository, job 217169 resumed a dense-shaped bargainer at update 101 with a full-state critic difference (a second value head on the macro encoder, unnormalized, without shaping or completion bonus) as its only reward; the training agreement rate fell from 60.7\% at update 102 to 3.6\% at update 180, and its update-150 evaluation reported 0.9\% success despite 479.5 attempts per game (Figure~\ref{fig:historical-collapse}). A second full-state attempt on February 26, trained fresh with normalization and shaping but without a completion bonus, stayed at 4\% agreement for 100 updates; its raw per-trade critic difference had a standard deviation of 0.004 to 0.007 against 0.12 to 0.16 for the resource critic in the runs that followed. Without an allocation-sensitive value signal the acceptance decision has nothing to optimize, and the bargainer drifts to whichever extreme the residual reward favors: never agreeing when that reward is zero, always agreeing when it is a small positive bonus. The controls carry the same bonus and remain selective.

%%%%%%%%%%%%%%%%%%%%%%%%%%%%%%%%%%%%%%%%%%%%%%%%%%%%%%%%%%%%%%%%%%%%%%
\section{Future Work}
\label{sec:future}
\noindent The ablations should be extended to a second seed per arm and carried to update 400 at ten points, where the league bargainer makes most of its gain, to settle whether the learned signal and the build-cost potential separate at full depth; a matched comparison isolating PFSP, anchors, gating, and exploiter donations remains open. The placement result points to a concrete change: an explicit pip feature per tile and node in the macro observation, and a curriculum or auxiliary target for initial placement, followed by a repeat of the swap experiment to test whether the macro policy then contributes. Fixed heuristic opponents, greedy placement with a scripted build order and rule-based trade acceptance, would provide the external yardstick this evaluation lacks, and a hybrid of scripted placement with the learned policies would measure how much of the placement gap survives against opponents that also place well.

A second direction is behavioral generalization. Per-offer analyses stratified by game phase, resource scarcity, and outside-option rates could measure offer selectivity and exchange composition directly, replacing card counts with a valuation. Human comparisons would be needed to move from economically recognizable behavior to quantitative claims about similarity to human bargaining or human pace of play. Finally, the interface can be tested beyond Catan: a transferable-resource task with different downstream dynamics would assess whether learning a resource-sensitive continuation critic remains an effective way to train negotiation.

\end{document}